%% file: arxiv.tex
\documentclass[journal]{IEEEtran}
\usepackage[acronym]{glossaries}
\usepackage{graphicx}
\input{acronyms}
\usepackage{comment}
\usepackage{tikz}
\usetikzlibrary{arrows.meta, positioning, calc}
\usepackage{standalone}

\ifCLASSINFOpdf
\else
\fi
\begin{document}
%
\title{Onboard Georeferencing on a CubeSat: \\In-Orbit Demonstration Enabling Location-Aware Data Reduction}
%
%
%

\author{Corrado~Chiatante,~\IEEEmembership{Member,~IEEE,}
        Simen~L.~Eine,
        Samuel~Boyle,~\IEEEmembership{Graduate Student Member,~IEEE,}
        Erik~Lewerenz,~\IEEEmembership{Graduate Student Member,~IEEE,}
        Roger~Birkeland,~\IEEEmembership{Member,~IEEE,}
        and~Milica~Orlandi\'c,~\IEEEmembership{Member,~IEEE}%
        
\thanks{This work was supported by the Research Council of Norway through the project ``Observational Pyramid with Hyperspectral Nano-Satellites for Ocean Science (HYPSCI)'' under Grant 325961, the project ``Real-Time Remote Hyperspectral Imaging on Aerial Vehicles and Small Satellites (ARIEL)'' under Grant 333229, the project ``Automatic Super Agile Small-Satellite Operations'' under Grant 353062, and Polhavet/Arctic Ocean 2050 under Grant 363568. (Corresponding author: Corrado Chiatante.)}
\thanks{Corrado Chiatante, Simen L. Eine, Samuel Boyle, Erik Lewerenz, Roger Birkeland, and Milica Orlandi\'c are with the Department of Electronic Systems, Norwegian University of Science and Technology, 7491 Trondheim, Norway (e-mail: corrado.chiatante@ntnu.no).}%
\thanks{This work has been submitted to the IEEE for possible publication. Copyright may be transferred without notice, after which this version may no longer be accessible.}}

%
%

\markboth{Submitted to IEEE Journal on Miniaturization for Air and Space Systems}%
{Chiatante \MakeLowercase{\textit{et al.}}: Onboard Georeferencing on a CubeSat}
%



\maketitle

\begin{abstract}
Small satellites increasingly carry high data-rate payloads, but they are still constrained in downlink capabilities. Onboard processing can reduce the data volume to be transmitted to the ground. Many applications require the captured data to be accurately referenced to the exact location on the Earth's surface. This work presents an in-orbit demonstration of an onboard pipeline that provides absolute georeferencing with global coverage of coastal and lacustrine regions. The pipeline relies only on a coastline reference database, stored on the satellite, together with uplinked orbital elements, commanded attitude, and imaging timestamps.
It employs a field-programmable gate array (FPGA)-accelerated one-dimensional convolutional neural network (1D-CNN) to label the HYPSO-2 hyperspectral data as sea, land, or cloud. It matches these labels against the coastline database with two indirect georeferencing methods: the feature-based MEGSSI framework and contour matching.  
On a test set of 20 captures, both methods provide sub-pixel accuracy when the root mean square error (RMSE) is assessed. Starting from direct georeferencing based on the commanded attitude, where the RMSE reaches 16.65 pixels, the error provided by MEGSSI and contour matching is measured at 0.59 and 0.94 pixels, respectively. The whole onboard georeferencing pipeline takes 28.4 s on average for the same 20 captures. 
Two use cases are then explored to show the benefit of having sub-pixel geolocation onboard: river plumes are extracted with onboard anomaly detection, and islands with island tracking, showing that downlinking only the data of interest could reduce the data volume by up to 98.5\,\% for the captures processed onboard HYPSO-2.

\end{abstract}


%
\IEEEpeerreviewmaketitle

\section{Introduction}
\gls{eo} missions using small satellites and CubeSats have grown rapidly in number and capability, driven by increasingly advanced payloads and onboard computing platforms.
However, the resulting increase in data generation has not been matched by the limited downlinking capability these satellites typically offer. To address this bottleneck, onboard processing has emerged as a key strategy for reducing communication demands by performing computationally intensive tasks, such as detection, classification, and segmentation, directly on the satellites and transmitting only the most relevant information to the ground \cite{barretta_toward_2026}. 

The feasibility of onboard analytics has been demonstrated across a range of computational platforms. For example, segmentation-based data prioritization has been proposed to discard information with low scientific value, achieving up to 42\,\% improvement in data-budget efficiency during ground-based evaluations \cite{chatar_onboard_2024}.
The $\Phi$Sat-1 mission was the first to run a deep \gls{cnn} onboard a dedicated \gls{ai} processor, performing cloud detection using the Intel Movidius Myriad 2 \gls{vpu}~\cite{giuffrida2021varphi}. 
Similarly, a 1D-CNN for real-time sea-land-cloud segmentation was implemented on an onboard \gls{cpu} and evaluated using hyperspectral imagery from the \gls{hypso} mission \cite{justo2025hyperspectral}, while a subsequent work presented a \gls{fpga}-accelerated implementation of the same algorithm \cite{Boyle2025accelerator}. More recently, \gls{gpu}-based platforms have been investigated for computationally demanding tasks such as real-time subpixel mapping \cite{impieri_onboard_2026}.
Despite these advances, the computational resources available on small satellites remain severely constrained by power, mass, volume, and cost limitations \cite{cratere_-board_2024}.

Accurate georeferencing is a prerequisite for many onboard Earth-observation applications, as detections and extracted information can only be acted upon if they are associated with a precise location on the Earth's surface.  Consequently, accurate georeferencing is considered a fundamental processing step for satellite data processing pipelines \cite{meoni2024unlocking}.

Georeferencing methods can be broadly categorized as \textit{direct} and \textit{indirect}.
\textit{Direct} georeferencing computes the geographic coordinates of each pixel using the satellite's telemetry, including attitude and position information at the capture time. The achievable accuracy is therefore bounded by the quality of the underlying attitude estimation and orbit determination subsystem, which are commonly based on resource-constrained \gls{cots} hardware in small satellites and CubeSats \cite{chiatante2026megssi}.
\textit{Indirect} georeferencing methods correct these initial estimates by registering the captured image against relevant geospatial reference data through computer-vision techniques.
Image registration methods are commonly divided into feature-based, area-based, and deep-learning-based categories~\cite{zhang2021multimodal}. 
For georeferencing, existing feature-based approaches include contour matching~\cite{eugenio_marques} and feature matching~\cite{chiatante2026megssi}, while area-based matching has also been applied~\cite{wang_board_2023}. In addition, deep-learning approaches have been tested for registration between image pairs~\cite{disalvo2026onboard, inzerillo2026cad}.

Despite significant progress, onboard demonstrations remain limited. To the best of our knowledge, only Wang et al. \cite{wang_board_2023} reported an onboard implementation, where images acquired by the Qilu-3 satellite were matched against a preloaded database of selected reference regions. 
While effective for the targeted locations, this approach relies on storing references before launch and would require substantially larger onboard databases to support global-scale operations or opportunistic acquisitions.
The other approaches found in the literature have only been evaluated through ground-based processing pipelines.

To address the memory limitations associated with onboard image registration, we previously introduced \gls{megssi}, a georeferencing framework for resource-constrained satellites that combines sea-land-cloud segmentation with feature matching against a compact coastline database \cite{chiatante2026megssi}. The framework achieved sub-pixel georeferencing accuracy while substantially reducing the size of the required reference database and was benchmarked on hardware representative of the \gls{hypso} platform. However, its validation was limited to ground-based experiments, leaving onboard implementation and in-orbit demonstration as open challenges.
Furthermore, the study identified smooth coastlines as a challenging scenario for feature-based registration, suggesting contour matching as a complementary technique when distinctive image features are sparse or absent \cite{chiatante2026megssi}.

Building upon the previous work, this work advances \gls{megssi} from ground-based validation to onboard deployment and in-orbit demonstration. Specifically, we present a complete onboard georeferencing pipeline comprising (i) \gls{fpga}-accelerated sea-land-cloud segmentation, (ii) direct georeferencing based on orbit propagation and commanded spacecraft attitude, and (iii) indirect georeferencing using an onboard adaptation of \gls{megssi}. To improve robustness in challenging coastal scenes, the feature-based registration stage is complemented by a contour-matching approach, intended for cases where an insufficient number of reliable feature matches can be identified.

The resulting geolocation estimates are then exploited in two downstream applications. First, for river-plume anomaly detection, whose detected regions of interest are located through the corrected geolocation. Second, for island tracking, which selects regions of interest directly from their geographic location.
These applications are evaluated using ground-based datasets and then demonstrated onboard HYPSO-2.
Beyond validating the proposed georeferencing framework, these use cases show how accurate onboard georeferencing can support selective data extraction and event-driven processing, thereby reducing the data volume to be downlinked by transmitting derived products, potentially increasing the number of captures taken or reducing data latency.

The main contributions of this work are threefold: \begin{enumerate} 
\item We present and demonstrate an end-to-end onboard georeferencing pipeline that relies solely on uplinked timestamps, \gls{tle}, quaternions, and coastline reference database, together with the output of the \gls{fpga}-based segmentation architecture, moving from on-ground testing to deployment onboard an operational satellite.
\item We adapt the \gls{megssi} framework for onboard execution and enhance its robustness through the integration of contour matching as a complementary registration strategy. 
\item We demonstrate two georeferencing-enabled applications, river-plume anomaly detection and island tracking, showing how onboard georeferencing can augment satellite capabilities and increase spacecraft autonomy beyond serving as a geometric correction step.
\end{enumerate}

\section{The HYPSO Satellite}
The HYPSO-2 satellite is the second satellite of the \gls{hypso} mission, following HYPSO-1~\cite{grotte_hypso1_2022}, and it is in a \gls{sso} at around 570\,km of altitude, as of November 2026. The satellite is equipped with a \gls{hsing} pushbroom camera with 120 bands in the visible range, as well as an RGB camera that captures snapshots of the Earth's surface at higher resolution than the \gls{hsing} camera.

HYPSO-2's \gls{opu} handles image acquisition and processing. It features a Zynq-7030 \gls{soc}, which combines a dual-core ARM Cortex-A9 processing system running at 667\,MHz with programmable logic and 1\,GB of DDR3 memory~\cite{langer2023robust}. Computationally intensive processing can hence be offloaded to custom \gls{fpga} accelerators.

\section{Methodology}

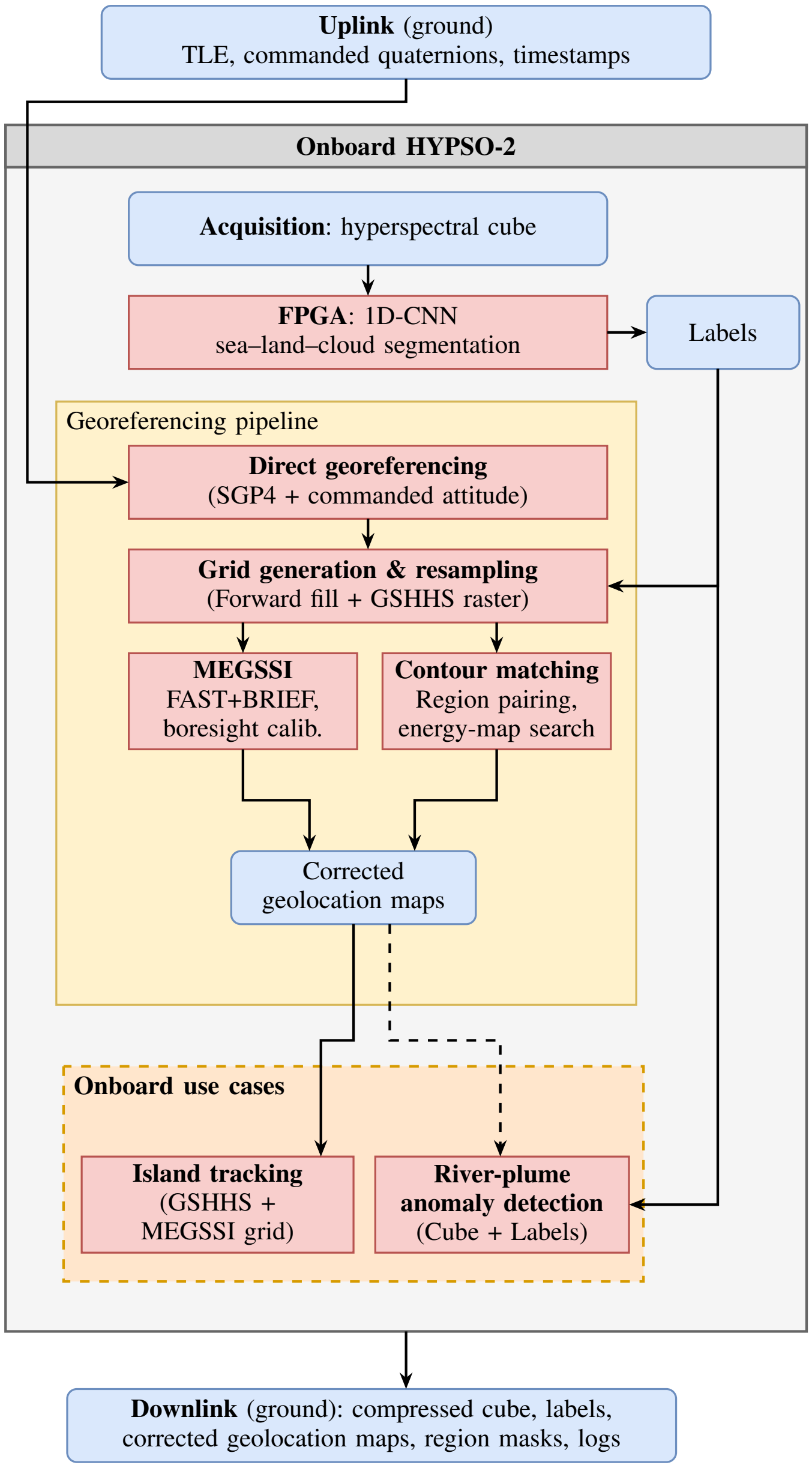
\begin{figure}[!t]
    \centering
    \resizebox{\columnwidth}{!}{\input{Figures/flowchart-overview-tikz.tex}}
        \caption{Implementation of the full pipeline for onboard georeferencing of captures for HYPSO-2. Red boxes denote processing steps and blue boxes the data exchanged between them; the yellow and orange areas group the georeferencing pipeline and the onboard use cases, respectively. The dashed arrow indicates that the corrected geolocation is a prerequisite for locating the detected anomalies, although it is not currently used by the region-selection algorithm.}
    \label{fig:pipeline}
\end{figure}

The complete onboard processing chain evaluated in this work is illustrated in Fig.~\ref{fig:pipeline}. The pipeline receives four inputs: the acquired hyperspectral image cube, a \gls{tle}, commanded attitude quaternions, and imaging timestamps. These inputs are processed by four main modules: onboard segmentation, direct georeferencing, grid generation and resampling, and indirect georeferencing. The orbital and attitude information is used by the direct georeferencing module to determine an initial estimate of the capture location, while the hyperspectral cube is processed by the segmentation module to generate a sea-land-cloud classification map. The outputs of these modules are combined during grid generation and resampling to create co-registered raster representations of both the observed scene and reference shoreline data. These products are then processed by the indirect georeferencing algorithms to refine the estimated location and produce the final georeferenced capture. This is the basis for the downlink-reduction use cases considered in this work.

\subsection{Onboard Segmentation}
\label{sec:segmentation}
Sea-land-cloud segmentation is performed onboard the satellite using an FPGA-accelerated implementation developed by Boyle et al.~\cite{Boyle2025accelerator} and deployed on the \gls{hypso} mission. The module processes the acquired hyperspectral cube and assigns each pixel to one of three classes: sea, land, or cloud. The resulting segmentation map serves as a common input to multiple stages of the processing pipeline. First, it is used by the indirect georeferencing methods to align the observed coastline with the \gls{gshhs} reference database and refine the estimated capture location \cite{wessel1996global}. Second, it is exploited by the Local \gls{rx} anomaly detector to mask non-water pixels, thereby restricting the analysis to homogeneous water regions and reducing the likelihood of irrelevant detections.

\subsection{Georeferencing Pipeline}
The georeferencing pipeline derives an initial estimate of the capture location from orbital and attitude information and subsequently refines this estimate using coastline-based image matching. The output of the direct georeferencing stage is combined with the segmentation results to generate a common raster representation of the observed scene and shoreline reference data, which forms the basis for the indirect georeferencing methods.

\subsubsection{Direct Georeferencing}
\label{sec:direct-georef}
Direct georeferencing provides an initial estimate of the capture location, relying only on attitude/telemetry data and the camera pinhole model \cite{chiatante2026megssi}. As of November 2026, HYPSO-2 does not have onboard and live access to GPS-derived satellite positions or measured attitude telemetry. 
Consequently, the initial geolocation estimate relies on the commanded attitude, capture timestamps, and the satellite position derived from \gls{tle} data. The commanded attitude is computed by the mission campaign planner, which schedules each capture's pointing using \gls{tle}-based orbit predictions \cite{berg2023ground}.
The position error of SGP4-propagated \glspl{tle} is typically around 1\,km at epoch and can be kept around 1--3\,km with daily updates~\cite{khairallah2023ephemeris}.

Prior to image capture, the most recent \gls{tle}, updated daily, is uplinked together with the commanded quaternions and capture timestamps. Onboard, the \gls{tle} is propagated using the SGP4 model via the open-source \texttt{perturb} library~\cite{ranu_perturb_2022} to extract satellite positions at each imaging timestamp. 
Direct georeferencing is then executed onboard using the propagated position and commanded attitude information. The commanded quaternion, defined from the \gls{lvlh} frame to the satellite body frame, is assumed constant during the acquisition, so that the satellite maintains a fixed pointing orientation while the pushbroom camera scans the Earth's surface along the ground track. 

The output of this module is a per-pixel latitude–longitude map representing the initial footprint of the capture, which is used to generate the common raster grid and resample the data onto it (Section~\ref{sec:grid-resampling}) before being refined by the indirect georeferencing methods. 
Further details on the mathematical formulation of direct georeferencing are reported in \cite{chiatante2026megssi}.

\subsubsection{Grid Generation and Resampling of Satellite Data and Ground Truth}
\label{sec:grid-resampling}
Both indirect georeferencing methods operate on a common raster grid generated from the satellite swath with a predefined spatial resolution and search extension \cite{chiatante2026megssi}. Since the satellite pixels do not align directly with the grid, some cells remain unlabeled after rasterization. These cells are assigned labels using a distance-weighted voting scheme among neighboring cells, with greater weight given to closer neighbors. This forward-filling approach is chosen due to its substantially lower computational cost than nearest-neighbor methods while maintaining comparable accuracy \cite{henriksen_efficient_nodate}.

In parallel, a reference image is generated by intersecting the vector geometries from the \gls{gshhs} dataset with the raster grid bounds and rasterizing the resulting land and water polygons onto the same grid \cite{chiatante2026megssi}. Here, both lakes and sea are retained from \gls{gshhs} so that inland water bodies can also provide a useful reference for matching. Onboard, the HIGH resolution level of \gls{gshhs} is used instead of the FULL level, as earlier tests in \gls{megssi} showed barely distinguishable shorelines between the two at the HYPSO-2 resolution, while the HIGH level requires approximately 80\,\% less storage~\cite{chiatante2026megssi, wessel1996global}. This is particularly important considering that uplink data rates are generally much lower than downlink data rates, so uploading a larger dataset would take considerably more time.
Nevertheless, the methods are compatible with any coastline reference dataset~\cite{chiatante2026megssi}, such as OpenStreetMap~\cite{OpenStreetMap}, which other missions could store onboard before launch to avoid the uplink constraints associated with its larger size.

Then, the satellite-derived segmentation map and the reference ground-truth images are represented on a common raster grid, enabling direct comparison using the contour-matching and feature-matching methods.

\subsubsection{Feature-Based Indirect Georeferencing (MEGSSI)}
\label{sec:feature-georef}

Feature-based georeferencing follows MEGSSI~\cite{chiatante2026megssi}, with two modifications introduced to reduce onboard execution time: the resampling of the satellite labels and the choice of feature detector and descriptor.

First, the satellite labels are resampled onto the grid with the forward-fill approach of Section~\ref{sec:grid-resampling} instead of the nearest-neighbor interpolation initially proposed in~\cite{chiatante2026megssi}.
Second, the detector and descriptor build on the comparison presented in~\cite{chiatante2026megssi}, where ORB~\cite{rublee2011orb}, SIFT~\cite{lowe2004distinctive}, and BRISK~\cite{leutenegger2011brisk} were evaluated. ORB was shown to be the most robust across the validation captures. Subsequent work targeting onboard deployment showed that a FAST detector~\cite{rosten2006fast} paired with a BRIEF-style descriptor~\cite{calonder2010brief} achieves a substantially lower computational time than both ORB and BRISK, while retaining a comparable number of matches to ORB~\cite{henriksen_efficient_nodate}. FAST identifies corner keypoints by comparing the intensity of a candidate pixel with that of its neighboring pixels, rather than using image gradients, which makes it faster but less robust to high levels of noise~\cite{rosten2006fast}. Then, BRIEF describes each detected keypoint with a binary string, enabling fast matching via the Hamming distance~\cite{calonder2010brief}.
Since direct-georeferencing errors are expected to be dominated by swath translation, the rotation invariance provided by ORB offers limited benefit. 
Consequently, the FAST detector with the BRIEF-style descriptor is selected for onboard deployment because of its lower computational cost.

Matching is performed on the 300\,m stereographic grid extended by 100\,km, and the filtering configuration of MEGSSI is retained~\cite{chiatante2026megssi}: Lowe's ratio test~\cite{lowe2004distinctive} with a threshold of 0.7, a maximum geodesic distance of 100\,km between matched keypoints, an affine RANSAC~\cite{fischler1981random} outlier rejection, and two DBSCAN~\cite{ester1996density} passes over the displacement angle and magnitude of each match (3$^\circ$ and 5\,km thresholds, respectively, with a minimum of three samples).

The matches that survive all filtering stages are converted into \glspl{gcp} by locating each keypoint in the swath. As in MEGSSI~\cite{chiatante2026megssi}, the \glspl{gcp} are then used to estimate a constant camera frame rotation by minimizing the reprojection error. 
The optimization is initialized using the commanded attitude and the \gls{tle}-propagated position, after which all pixels are re-georeferenced using the corrected attitude.
Because measured attitude and position estimates are unavailable onboard, the estimated rotation compensates not only for the attitude errors but also for the errors in the predicted position and capture time. For errors of a few kilometers, as expected for HYPSO-2, these mainly produce a near-uniform shift of the footprint, which can be largely absorbed by a small rotation, such as a pitch offset for along-track errors.
A minimum of four \glspl{gcp} is required to estimate the correction, below which the method is not able to correct the georeferencing error.

\subsubsection{Contour-Based Indirect Georeferencing}
\label{sec:contour-georef}
Feature-matching georeferencing may fail when the scene contains insufficient information, for example along smooth or cloud-obscured coastlines.
To address such cases, a contour-based method adapted from \cite{eugenio_marques} and tailored to \gls{hypso} in \cite{fathallah_onboard_nodate} is integrated as a complementary registration method. Although designed primarily for scenes where feature matching fails, it can be applied independently of the feature-matching results. A detailed description of the implementation is provided in \cite{fathallah_onboard_nodate}.

Land regions are first identified in the target and reference images using an eight-connected component operator. 
Regions that do not border water, which are often caused by cloud-obscured coastlines, and regions smaller than 18\,km$^2$ (200 grid cells at 300\,m resolution) are discarded. Each reference region is paired with the closest candidate target region whose centroid lies within 30\,km and whose area agrees to within a factor of two (ratio $\geq 0.5$). These thresholds are selected from empirical observations of direct georeferencing error while maintaining robustness to partial cloud cover \cite{fathallah_onboard_nodate}.

A gradient energy map is computed from the segmented image to extract the pixels along the land–water edge.
The local gradient magnitude is estimated using a Sobel operator, normalized, and negated such that stronger coastlines correspond to lower energy values.
To suppress spurious local minima, the map is then smoothed with a Gaussian filter. Pixels adjacent to clouds, identified by dilating the cloud mask, are set to the highest energy value to prevent cloud-obscured coastlines from influencing the alignment \cite{eugenio_marques,fathallah_onboard_nodate}.

For each matched region, the reference contour is first translated so that the centroids of the reference and target regions coincide, and subsequently refined with a coarse-to-fine search. At each iteration, candidate translations within the current search window are evaluated against the energy map, after which the best solution is retained, and both the smoothing level and search radius are halved. The initial search radius depends on the region area, and the optimization terminates when an iteration yields no further improvement \cite{fathallah_onboard_nodate}.

The locally optimized contour points from all matched regions are pooled into a single set to estimate a global affine transformation by least squares, following the global consolidation strategy of \cite{eugenio_marques}. Prior to fitting, outliers are rejected using RANSAC, where minimal samples of three point correspondences are used to estimate candidate affine models.
Points whose reprojection error exceeds 10 grid cells (3\,km) are discarded, and the remaining contour points are used in the final least-squares fit.
Then, the inverse of the estimated transformation is applied to the grid coordinates of the direct georeferencing estimate, and the resulting coordinates are inverse-projected to WGS84 to produce the final per-pixel geolocation map.

When no regions can be matched, for example under extensive cloud cover, the contour-based method is considered to have failed.

\section{Use Cases}
The georeferencing framework is designed to provide geolocation information onboard the satellite, enabling geographically informed processing directly after image acquisition. The resulting location-aware products can support a range of Earth-observation applications, including river-plume monitoring and island-region tracking. Rather than downlinking complete hyperspectral scenes, only application-relevant information products or image subsets need to be transmitted, thereby reducing downlink requirements.

\subsection{River-Plume Anomaly Detection}
\label{sec:river-plume}

River plumes can be detected from space because their spectral signatures differ from the surrounding water.  
Onboard marine anomaly detection has recently been tested in orbit on the $\Phi$sat-2 satellite, combining sea segmentation, a self-supervised encoder of sea patches with anomaly detection, and optional characterization of phenomena such as oil spills, algae blooms, and sediment plumes~\cite{szywala2026onboard}.

In this work, river-plume detection is performed using a local variant of the \gls{rx} anomaly detector \cite{reed_rx_1990}, which identifies pixels whose spectra deviate from the local ocean background. The \gls{rx} detector is selected because of its computational simplicity, lack of training requirements, and extensive use in hyperspectral anomaly-detection literature.

The detector operates on 75 spectral bands and is restricted to cloud-free open-water pixels identified from the segmentation map.
To mitigate contamination from cloud edges and thin haze, cloud pixels are dilated by 5\,px using a 4-connected neighborhood. The sea mask is further eroded by 2\,px to remove shoreline effects, and water bodies smaller than 10\,000\,px are discarded to prevent lakes and ponds from dominating the anomaly ranking. 

The background covariance matrix $\boldsymbol{\Sigma}$ is estimated once per capture from the remaining open-water pixels. For each pixel $\mathbf{x}$, the anomaly score is computed as the squared Mahalanobis distance from the mean $\boldsymbol{\mu}_\mathrm{loc}$ of its local background,
\begin{equation}
    s(\mathbf{x}) = (\mathbf{x}-\boldsymbol{\mu}_\mathrm{loc})^{\top}\,\boldsymbol{\Sigma}^{-1}\,(\mathbf{x}-\boldsymbol{\mu}_\mathrm{loc}),
\end{equation}
where $\boldsymbol{\mu}_\mathrm{loc}$ is computed from a dual-window neighborhood consisting of an outer $21\times21$ window and an excluded inner $9\times9$ guard window. Excluding the guard region prevents the target pixel and its immediate neighborhood from influencing the background estimate.

To retain only the most informative parts of the capture, the most significant anomaly regions are selected for transmission. The anomaly map is first thresholded at the 95$^{\textrm{th}}$ percentile of the positive scores, after which connected components smaller than 10\,px are removed. Spatially proximate components are merged into a single candidate region, and candidates containing fewer than 400 anomalous pixels are discarded.
Finally, to limit the downlink volume, at most three regions, those with the largest cumulative anomaly scores, are selected and transmitted as bounding boxes. Each bounding box is limited to 10\,\% of the image area.

Although the detector operates only on the full cube and the segmentation labels, the corrected geolocation is a prerequisite for locating a detected plume directly onboard, rather than only identifying it at the pixel level, which could in the future enable early alerts or follow-up acquisitions scheduled onboard.

\subsection{Object Tracking: Island Tracking}
\label{sec:island-tracking}
The availability of corrected latitude and longitude geolocations onboard enables the extraction of regions of interest directly by their geographic location. 
\gls{hypso} observations are primarily acquired over coastal regions, where the scientific value is concentrated in coastal waters surrounding islands and archipelagos, while a large fraction of each capture often consists of open ocean.
Consequently, it is possible to reduce the data volume by downlinking only the image regions associated with islands and their surrounding coastal waters without losing the scientifically relevant information.

Island locations are identified from the same \gls{gshhs} reference database used for indirect georeferencing. First, the image footprint is built as a polygon from the corrected geolocation of the swath border pixels. 
The footprint polygon is then intersected with the \gls{gshhs} land polygons to identify all landmasses contained within the capture. 
The resulting intersections are clipped to the image footprint, and islands with an area smaller than 2\,km$^2$ are discarded. Similarly, since this experiment focuses on small islands, captures containing a landmass larger than 5000\,km$^2$, or in which land covers more than 50\,\% of the image, are skipped and no mask is generated. The same applies when no \gls{megssi}-corrected geolocation is available onboard, for example when indirect georeferencing fails.

The remaining islands are then extended by a 5\,km margin in every direction to retain surrounding coastal waters and to accommodate residual georeferencing errors. This margin can be tuned, and ensures that the selected region is independent of variations in along-track and across-track pixel dimensions. 
The buffered polygons are rasterized onto the image by testing whether the corrected geolocation of each pixel lies within any buffered polygon. The union of the resulting masks defines the set of pixels selected for downlink.

\section{Onboard Processing Architecture and In-Orbit Deployment}
The payload on HYPSO-2 includes an \gls{hsing} camera and an onboard  processing unit (\gls{opu}). The \gls{opu} is based on a Xilinx Zynq-7030 \gls{soc}, which integrates a dual-core ARM Cortex-A9 processing system (PS) and programmable logic (PL), enabling FPGA-based hardware acceleration. It runs a custom Linux distribution generated using the AMD Xilinx PetaLinux toolchain.
Following image acquisition, the \gls{opu} executes a baseline onboard processing pipeline in which camera frames are received and binned before the resulting \gls{hsing} cube is compressed according to the \gls{ccsds} 123.0-B-1 standard \cite{CCSDS_123_0_B_1}. Computationally intensive tasks, including image compression and one-dimensional sea-land-cloud segmentation, are accelerated in the PL, whereas georeferencing and application-specific processing are executed on the resource-constrained PS. Data are exchanged between the PS and PL, enabling efficient partitioning of computational tasks \cite{langer2023robust}.

All capture products, together with the \gls{gshhs} reference database, are stored on the SD card of the \gls{opu}~\cite{langer2023robust}. During processing, an \gls{hsing} cube is loaded into a dedicated region of the \gls{opu} DRAM reserved for \gls{hsing} data. This shared memory region is accessible by both the PS and PL and is used for data exchange between the two subsystems \cite{langer2023robust}, so that both PL-accelerated processing steps and anomaly detection operate directly on data stored in this memory region.
All other data, such as the \gls{gshhs} reference database or the corrected geolocation maps, are not assigned a reserved region but are allocated dynamically in the remaining DRAM when used for processing, depending on the available memory. The resulting data products are written to the SD card and subsequently read back when buffered to the \gls{pc} for downlink.

Before deployment, the complete processing chain was tested on the HYPSO-2 FlatSat, a ground testbed that replicates the payload hardware and relevant satellite-bus interfaces. The FlatSat contains the same payload hardware as HYPSO-2 and runs the same operating systems and software, providing a flight-representative environment for testing the onboard processing pipeline evaluated in this work.

\subsection{Onboard Processing Pipeline}
\begin{figure}[h]
    \centering
    \resizebox{\columnwidth}{!}{\input{Figures/processing-overview-tikz.tex}}
    \caption{HYPSO-2 onboard processing pipeline and task allocation between the PS (CPU) and PL (FPGA). Blue boxes indicate data files stored on the SD card on the \gls{opu}.}
    \label{fig:georef_pipeline}
\end{figure}
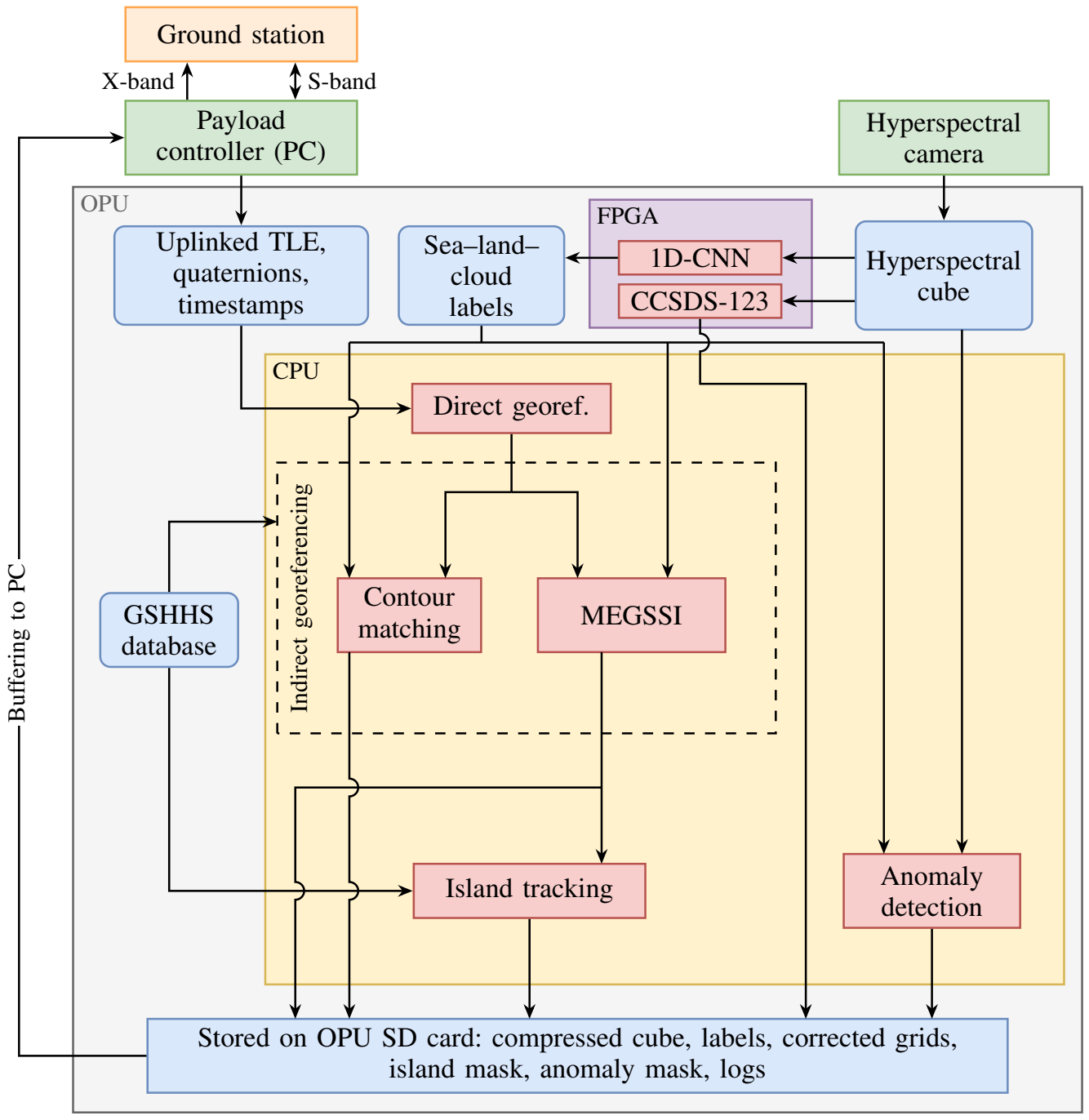

Fig.~\ref{fig:georef_pipeline} shows the onboard processing chain and its mapping onto the HYPSO-2 processing architecture. Red boxes denote processing steps, blue boxes denote data products stored on the \gls{opu}, and green boxes denote hardware elements external to the \gls{opu}. Before each capture, a script is uplinked to the \gls{pc} of the satellite bus containing the capture parameters, the imaging timestamps, the commanded attitude quaternions, and the latest \gls{tle}. After acquisition, the 1D-\gls{cnn} implemented in the PL produces the sea--land--cloud labels of the cube (Section~\ref{sec:segmentation}). Direct georeferencing then propagates the \gls{tle} to the imaging timestamps and computes the initial per-pixel geolocation from the commanded attitude (Section~\ref{sec:direct-georef}). Both indirect georeferencing methods take this initial estimate and the segmentation labels as input and produce corrected geolocation grids (Sections~\ref{sec:feature-georef} and~\ref{sec:contour-georef}). Island tracking uses the corrected geolocation from \gls{megssi} to extract the island regions (Section~\ref{sec:island-tracking}), while anomaly detection operates on the full \gls{hsing} cube, masked with the segmentation labels (Section~\ref{sec:river-plume}). The resulting products are then stored on the SD card of the \gls{opu}, ready for buffering and downlink.

\subsection{In-Orbit Deployment and Operations}

A set of previously downlinked captures was used on the FlatSat as a test database to verify the output of each step of the pipeline in Fig.~\ref{fig:georef_pipeline}, and to iterate on the implementation before in-orbit deployment.

The processing steps running on the \gls{cpu} were cross-compiled for the ARM processor of the \gls{opu}, while the segmentation accelerator was deployed as an \gls{fpga} bitstream. 
Both were then uplinked to the satellite together with the \gls{gshhs} reference database.
After compression, the \gls{gshhs} HIGH database, including both sea (level~1) and lake (level~2) shorelines, amounts to 23.9\,MB, while the applications require 5.9\,MB, resulting in a total uplinked volume of 29.8\,MB.

Since deployment, the georeferencing pipeline has been executed onboard after every capture. The generated products, including segmentation labels, corrected geolocation grids, region masks, and processing logs, are stored on the SD card of the \gls{opu} and subsequently buffered to the \gls{pc} together with the compressed \gls{hsing} cube and payload telemetry \cite{langer2023robust}, enabling downlink through the X-band radio. The corrected geolocation grids have been successfully transmitted to the ground together with the corresponding captures.

\subsection{Compression Strategies for the Data-Reduction Use Cases}
\label{sec:compression-onboard}
In this work, river-plume detection and island tracking generate onboard only binary masks of the selected regions. These masks are downlinked together with the full compressed \gls{hsing} cube. The data volume could be reduced further by transmitting only the regions of interest (ROIs). However, the selected regions may have arbitrary dimensions, and a single capture may contain multiple spatially separated ROIs.

The CCSDS-123 compression accelerator \cite{orlandicParallelFPGAImplementation2019} running on PL processes a full cube in approximately 0.19\,s, compared with approximately 400\,s for the software implementation running on the \gls{cpu} \cite{langer2023robust}. However, each FPGA-based accelerator design only supports a fixed set of image dimensions. Although the HYPSO-2  \gls{opu} supports \gls{fpga} reconfiguration and can load precompiled designs for different image sizes \cite{eine2024reconfiguration}, supporting arbitrarily sized ROIs would require generating and maintaining a library of compression bitstreams covering a wide range of image dimensions. Optimizing such a solution is left for future work.

Two alternative strategies can be considered with the current hardware. Both were evaluated on the ground, as the current onboard pipeline downlinks only the region masks. The first, referred to as the software strategy, compresses only the pixels inside the selected regions of interest on the \gls{cpu}, together with metadata describing their position in the image for decompression and reconstruction on the ground. Since the CCSDS-123 compressor processes each pixel sample only once~\cite{vorhaug2024high}, the execution time scales approximately linearly with the number of compressed pixels. Retaining 1.2--10.0\,\% of the original cube is therefore expected to require approximately 5--40\,s, estimated by scaling the approximately 400\,s needed to compress a full cube in software on the \gls{cpu}~\cite{langer2023robust}.

The second approach, referred to as the hardware strategy, sets all pixel samples outside the regions of interest to zero and compresses the full \gls{hsing} cube with its nominal size on the \gls{fpga}. However, the sample-adaptive entropy coder of the CCSDS-123 implementation used on HYPSO-2 spends at least 1\,bit per sample~\cite{CCSDS_120_2_G_1}, even for the zero-valued pixels. Consequently, a binned HYPSO-2 cube of size $598 \times 1092 \times 120$, an all-zero frame, still compresses to 9.8\,MB. A masked full-frame product can therefore never be smaller than this limit, regardless of the retained area.
To illustrate the difference, two river-plume captures from Table~\ref{tab:plume_reduction} are chosen: Vancouver (2025-07-17), with one of the smallest retained areas (1.5\,\%), and the Danube estuary (2026-10-07), with the largest retained area (10.0\,\%). In ground tests, the hardware strategy produces compressed products of 11.45\,MB and 18.42\,MB, respectively, whereas the software strategy yields 1.21\,MB and 8.07\,MB. The software strategy is therefore adopted as the basis for estimating the minimum data volume required to downlink information contained within the selected regions of interest.

\section{Results}
The proposed onboard georeferencing framework is evaluated using captures acquired by HYPSO-2 during in-orbit operation. First, georeferencing accuracy is assessed across a diverse set of targets and imaging conditions. Subsequently, the operational performance of the onboard processing pipeline, including region-of-interest extraction and data-volume reduction, is analyzed.

\subsection{Georeferencing Accuracy}
\label{sec:results-error}

The georeferencing accuracy assessment is conducted using 20 captures acquired over heterogeneous targets and environmental conditions spanning multiple continents, with cloud cover ranging from 0.1\,\% to 61.7\,\%, and both coastal and lake scenes. Table~\ref{tab:georef_captures} summarizes the evaluation dataset, including capture locations, acquisition times, and cloud coverage derived from the onboard segmentation results. 

These captures were selected among scenes containing partial cloud cover that does not completely obscure the coastlines or lakes, so that both indirect georeferencing methods could be evaluated, while ensuring that enough landmarks could be identified manually in the RGB composites.

\begin{table}[!t]
\centering
\caption{Captures used for validating the georeferencing results.}
\label{tab:georef_captures}
\footnotesize
\setlength{\tabcolsep}{3pt}
\begin{tabular}{lrrccr}
\hline
Target Name & Lat [$^\circ$] & Lon [$^\circ$] & Date & Time [UTC] & Cloud [\%] \\
\hline
Annapolis & 39.12 & -76.35 & 2026-10-30 & 15:53 & 7.9 \\
Bankspeninsula & -43.77 & 172.97 & 2026-10-27 & 22:35 & 38.2 \\
Bayofkotor & 42.43 & 18.66 & 2026-11-04 & 09:35 & 42.3 \\
Chapala & 20.24 & -103.07 & 2026-10-30 & 17:34 & 7.1 \\
Chesapeake & 37.79 & -76.10 & 2026-10-28 & 15:50 & 19.7 \\
Dahlak & 16.00 & 40.38 & 2026-10-31 & 08:00 & 0.7 \\
Florida & 26.40 & -82.12 & 2026-11-06 & 16:07 & 10.5 \\
Foca & 38.71 & 26.70 & 2026-10-29 & 09:26 & 61.7 \\
Grizzlybay & 38.05 & -121.89 & 2026-11-05 & 19:14 & 0.4 \\
Hooghly & 21.85 & 88.06 & 2026-11-06 & 04:55 & 0.1 \\
Kemigawa & 35.61 & 140.02 & 2026-11-06 & 01:39 & 10.6 \\
Lakebalkhash & 46.14 & 74.22 & 2026-10-28 & 06:11 & 2.4 \\
Lakevictoria & -0.09 & 33.71 & 2026-11-01 & 08:06 & 11.9 \\
Longisland & 40.95 & -73.34 & 2026-10-25 & 15:44 & 0.1 \\
Losangeles & 33.56 & -118.12 & 2026-10-26 & 19:00 & 1.0 \\
Mvco & 41.33 & -70.57 & 2026-10-26 & 15:46 & 9.2 \\
Northaustralia1 & -13.64 & 126.17 & 2026-11-06 & 01:53 & 4.9 \\
S4smanual & 58.25 & 11.45 & 2026-11-03 & 11:05 & 14.7 \\
Sanjorgegulf & -46.07 & -65.37 & 2026-10-29 & 14:38 & 21.6 \\
Vancouver & 49.11 & -123.12 & 2026-11-01 & 19:05 & 35.2 \\
\hline
\end{tabular}
\end{table}

The georeferencing error is computed by comparing the generated latitude-longitude maps with manually georeferenced captures. Following the procedure described in~\cite{chiatante2026megssi}, RGB image composites are used to identify recognizable landmarks and to associate a reference geolocation with selected image pixels. Each manually georeferenced capture contains six~\glspl{gcp}.
For each of the six \glspl{gcp} in each of the 20 scenes, the error $\varepsilon_{ij}$ is defined as the geodetic distance between the manually selected reference location and the geolocation produced by the evaluated method, namely direct georeferencing, contour matching, or \gls{megssi}.

Since the ground pixel size varies between captures due to differences in viewing geometry, the error is normalized by the larger pixel dimension of each capture, corresponding to the along-track native pixel size $p_j$. The resulting pixel-domain error is therefore given by $e_{ij} = \varepsilon_{ij} / p_j$.
The \gls{rmse} for scene $j$ is computed as
\begin{equation}
    \mathrm{RMSE}_j = \sqrt{\frac{1}{6}\sum_{i=1}^{6} e_{ij}^{2}},
\end{equation}
while, following~\cite{chiatante2026megssi}, the errors from all captures are pooled to obtain the aggregated \gls{rmse} for each method,
\begin{equation}
    \mathrm{RMSE}_{\mathrm{agg}} = \sqrt{\frac{1}{N}\sum_{j=1}^{20}\sum_{i=1}^{6} e_{ij}^{2}},
\end{equation}
where $N = 6 \times 20 = 120$ is the total number of \glspl{gcp}.

Per-capture values are reported in Table~\ref{tab:georef_error_per_capture}, while Table~\ref{tab:georef_error} reports the aggregated \gls{rmse} across the 20 captures listed in Table~\ref{tab:georef_captures}. 
Direct georeferencing, based solely on the commanded attitude and \gls{tle}-propagated satellite position, yields an aggregated \gls{rmse} of 16.65\,px. Refinement using contour matching reduces the error to 0.94\,px, while \gls{megssi} further reduces it to 0.59\,px. Moreover, contour matching achieves sub-pixel accuracy in 13 of the 20 captures, compared with 19 for \gls{megssi}.

\begin{table}[!t]
\centering
\caption{Georeferencing RMSE per capture [px]. The last row reports the aggregated RMSE over all 120 GCPs.}
\label{tab:georef_error_per_capture}
\footnotesize
\setlength{\tabcolsep}{4pt}
\begin{tabular}{lcccc}
\hline
Capture & Date & Direct & Contour & MEGSSI \\
\hline
Annapolis       & 2026-10-30 & 16.80 & 0.54 & 0.40 \\
Bankspeninsula  & 2026-10-27 & 21.49 & 0.72 & 0.69 \\
Bayofkotor      & 2026-11-04 & 13.38 & 1.26 & 0.34 \\
Chapala         & 2026-10-30 & 15.86 & 1.88 & 0.61 \\
Chesapeake      & 2026-10-28 & 18.28 & 0.77 & 0.50 \\
Dahlak          & 2026-10-31 & 10.53 & 0.49 & 0.41 \\
Florida         & 2026-11-06 & 21.58 & 0.62 & 0.28 \\
Foca            & 2026-10-29 & 14.20 & 0.87 & 0.47 \\
Grizzlybay      & 2026-11-05 & 15.89 & 0.79 & 0.60 \\
Hooghly         & 2026-11-06 & 10.77 & 0.51 & 0.53 \\
Kemigawa        & 2026-11-06 & 12.55 & 0.48 & 1.03 \\
Lakebalkhash    & 2026-10-28 & 16.25 & 1.11 & 0.66 \\
Lakevictoria    & 2026-11-01 & 17.78 & 1.35 & 0.89 \\
Longisland      & 2026-10-25 & 12.80 & 0.46 & 0.32 \\
Losangeles      & 2026-10-26 & 13.42 & 0.72 & 0.68 \\
Mvco            & 2026-10-26 & 16.48 & 0.54 & 0.50 \\
Northaustralia1 & 2026-11-06 & 14.24 & 0.93 & 0.59 \\
S4smanual       & 2026-11-03 & 15.85 & 1.07 & 0.52 \\
Sanjorgegulf    & 2026-10-29 & 26.48 & 1.03 & 0.48 \\
Vancouver       & 2026-11-01 & 19.56 & 1.17 & 0.65 \\
\hline
Aggregated \gls{rmse}     &            & 16.65 & 0.94 & 0.59 \\
\hline
\end{tabular}
\end{table}

\begin{table}[!h]
\centering
\caption{Georeferencing error over 20 captures for the different methods.}
\label{tab:georef_error}
\footnotesize
\setlength{\tabcolsep}{3.5pt}
\begin{tabular}{lcc}
\hline
Method & RMSE [px] & Captures with RMSE $<$ 1\,px \\
\hline
Direct                   & 16.65 &  0/20 \\
Contour                  &  0.94 & 13/20 \\
MEGSSI &  0.59 & 19/20 \\\hline
\end{tabular}
\end{table}

\subsection{Run-time Analysis}
The onboard processing time of the georeferencing pipeline is evaluated on the same dataset. The sea-land-cloud segmentation is accelerated on the FPGA of the Zynq-7030 \gls{soc}~\cite{Boyle2025accelerator}, while the remaining processing stages are executed on the dual-core ARM Cortex-A9 processing system. 

To enable a direct comparison of the two refinement methods, both matching stages are executed for every scene. Consequently, the reported run-time includes the execution time of both contour matching and \gls{megssi}.
Table~\ref{tab:runtime} summarizes the execution time of each processing stage over the 20 captures. The complete georeferencing pipeline requires 28.40\,s on average, with \gls{megssi}, segmentation, and contour matching each accounting for roughly 30\,\% of the total, and direct georeferencing for about 10\,\%.

\begin{table}[!h]
\centering
\caption{Onboard processing time per stage over the captures reported in Table~\ref{tab:georef_captures}.}
\label{tab:runtime}
\footnotesize
\setlength{\tabcolsep}{3.5pt}
\begin{tabular}{lccccc}
\hline
Stage & Mean [s] & Std [s] & Min [s] & Max [s] & Share [\%] \\
\hline
CNN labels & 8.14 & 0.06 & 8.09 & 8.24 & 28.64 \\
Direct georef & 2.89 & 0.04 & 2.82 & 2.94 & 10.18 \\
MEGSSI & 9.60 & 0.94 & 8.56 & 11.56 & 33.79 \\
Contour matching & 7.78 & 1.13 & 6.34 & 10.30 & 27.39 \\
\hline
Total & 28.40 & 1.97 & 25.89 & 32.85 & 100.00 \\
\hline
\end{tabular}
\end{table}

\subsection{In-Orbit Performance of the Georeferencing Pipeline}
\label{sec:results-inorbit}
Between 25 October and 6 December 2026, the pipeline processed 281 captures onboard. Of these, 60 can be categorized into scenarios where the methods are not expected to work, such as miscellaneous processing or acquisition errors not related to the methodology (11), no usable coastlines in the \gls{gshhs} reference (34), as in Antarctica, open ocean, or inland areas with only a few small water bodies, and scenes with less than 1\,\% of the pixels labeled as water (15).

For the remaining 221 captures, \gls{megssi} produced a correction in 170 cases (77\,\%), and in 88\,\% of the captures with less than 20\,\% cloud cover.
These 51 failures can be attributed to an insufficient number of reliable matches, due to clouds obstructing coastal areas, small islands and straight coastlines not providing enough distinctive features, segmentation errors, and local inaccuracies in the \gls{gshhs} reference.

\begin{figure}[!t]
    \centering
    \includegraphics[width=\columnwidth]{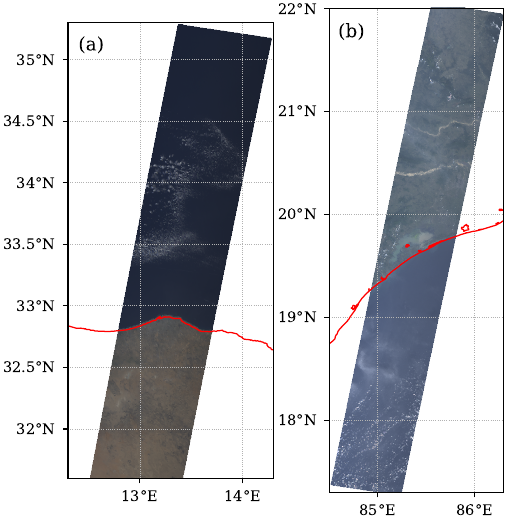}
    \caption{RGB composites of two HYPSO-2 captures where \gls{megssi} did not succeed in identifying a \gls{gcp} set, georeferenced onboard with contour matching, with the \gls{gshhs} coastline in red: (a) Tripoli, November 15$^{\mathrm{th}}$, 2026, 09:54~UTC; (b) Chilika Lake, November 14$^{\mathrm{th}}$, 2026, 05:08~UTC.}
    \label{fig:contour_onboard}
\end{figure}

Interestingly, contour matching provided a corrected geolocation for some captures where \gls{megssi} failed, such as scenes with straight coastlines, where feature matching found too few reliable \glspl{gcp}. Two of these are reported in Fig.~\ref{fig:contour_onboard}, showing how the method can complement \gls{megssi} and serve as an alternative when it fails.

\subsection{Case Study Validation}
In this section, the proposed data-volume reduction pipelines for river-plume anomaly detection and island tracking are explored through both ground-based and in-orbit validation. Both use case algorithms were deployed onboard HYPSO-2 during a campaign conducted between 12 and 25 November 2026.  
Anomaly detection was active from 12 to 17 November, whereas island tracking remained active throughout the campaign. In both cases, the application-specific processing was executed after georeferencing.

River-plume anomaly detection was applied onboard to all 58 captures acquired from 12 to 17 November, regardless of proximity to an estuary. Two of these scenes contained river plumes and are analyzed in detail below.
Similarly, island tracking was applied onboard to all 98 captures acquired between 12 and 25 November and generated an island mask for 10 captures. The remaining captures were skipped either because of the constraints introduced in Section~\ref{sec:island-tracking} or because no \gls{megssi}-corrected geolocation was available.

\subsubsection{Case Study: Anomaly Detection of River Plumes}
Only two of the captures processed onboard contained river plumes, as the campaign was not limited to estuarine areas. Therefore, to further evaluate the potential data reduction, anomaly detection was applied on the ground to 12 additional captures containing river plumes, using the same implementation.
Table~\ref{tab:plume_reduction} summarizes the data reduction obtained for these 12 captures, acquired over coastal and estuarine waters.

Using the pipeline described in Section~\ref{sec:river-plume}, one to three regions are selected for prioritized downlink from each scene, corresponding to 1.2\,\%--10.0\,\% of the image area. The retained fraction depends on the spatial extent and distribution of anomalous pixels. 
For these captures, the complete onboard processing chain of Fig.~\ref{fig:pipeline}, including FPGA-accelerated segmentation \cite{Boyle2025accelerator}, was executed on a Zynq-7000 development board running the same software as HYPSO-2.

The data volumes in Table~\ref{tab:plume_reduction} are estimated on the ground following the software strategy of Section~\ref{sec:compression-onboard}. Both the full captures and the cropped products are compressed losslessly with CCSDS-123~\cite{CCSDS_123_0_B_1}, reproducing the compressed size of the cubes downlinked by HYPSO-2. For the cropped product, only the pixels inside the selected regions are compressed, together with a binary mask of their positions in the image (less than 0.3\,kB per capture after compression), which allows the regions to be reconstructed on the ground.

The total downlinked volume of the 12 captures would be reduced from 909.7\,MB to 43.2\,MB, corresponding to a reduction of 95.3\,\%. Assuming the effective HYPSO-2 downlink rate of 4\,Mbit/s, based on empirical measurements acquired during the November 2026 campaign, the corresponding downlink time would decrease from 30.3\,min to 1.4\,min.

\begin{figure}[h]
    \centering
    \includegraphics[width=\columnwidth]{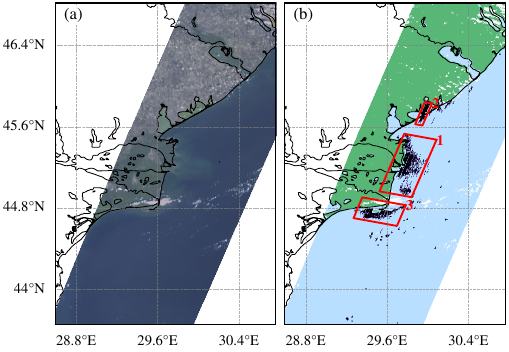}
    \caption{HYPSO-2 capture over the Danube estuary in the Black Sea on August 26$^{\mathrm{th}}$, 2025, at 09:26~UTC:  (a) RGB image, (b) anomaly pixels and the selected downlink regions.}
    \label{fig:plume_section7}
\end{figure}

\begin{figure}[h]
    \centering
    \includegraphics[width=\columnwidth]{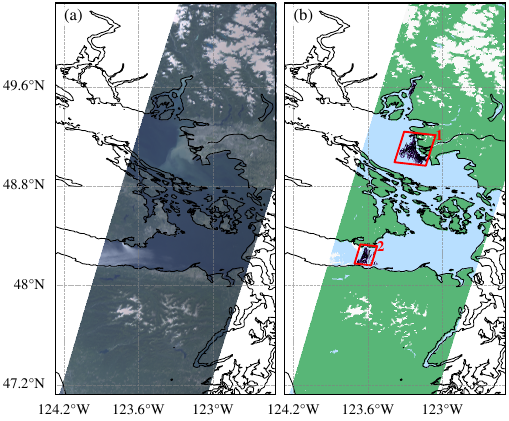}
    \caption{HYPSO-2 capture over Vancouver on July 17$^{\mathrm{th}}$, 2025, at 19:11~UTC: (a) RGB image, (b) anomaly pixels and the selected downlink regions.}
    \label{fig:plume_vancouver}
\end{figure}

Figs.~\ref{fig:plume_section7} and~\ref{fig:plume_vancouver} show representative examples of the anomaly-driven region selection. In both figures, panel~(a) shows the georeferenced RGB composite of the capture, while panel~(b) shows the detected anomalous pixels overlaid on the segmentation map together with the regions selected for downlink. In the Danube estuary example in Fig.~\ref{fig:plume_section7}, the turbid plume extends along the coastline, requiring three regions for adequate coverage.

In the Vancouver capture in Fig.~\ref{fig:plume_vancouver}, the highest-priority region corresponds to the Fraser River plume entering the Strait of Georgia. Region~2 corresponds to thin clouds that were not removed by the segmentation stage, illustrating how segmentation errors can propagate to the anomaly-detection stage and consume part of the available downlink budget. Conversely, the anomaly detector can highlight potentially misclassified pixels, providing a mechanism for identifying challenging samples and improving future segmentation-model training.

\begin{table}[!t]
\centering
\caption{Downlink volume of the full captures and of the selected anomaly regions. Both are losslessly compressed with CCSDS-123; the cropped volume includes the region mask. Downlink time for HYPSO-2 assumes 4\,Mbit/s.}
\label{tab:plume_reduction}
\footnotesize
\setlength{\tabcolsep}{2.5pt}
\begin{tabular}{lcccccc}
\hline
Capture & Reg. & Kept & Full & Crop & Red. & Downlink Time \\
 & & [\%] & [MB] & [MB] & [\%] & [s] \\
\hline
Hawke Bay 2026-08-23          & 3 & 6.7  & 71.3 & 5.13 & 92.8 & 143 $\rightarrow$ 10.3 \\
Manantiales 2026-10-14        & 3 & 5.0  & 71.5 & 3.64 & 94.9 & 143 $\rightarrow$ 7.3 \\
Manantiales 2026-10-15        & 3 & 5.9  & 70.6 & 4.27 & 94.0 & 141 $\rightarrow$ 8.5 \\
Mumbai 2026-10-06             & 1 & 1.6  & 73.9 & 1.24 & 98.3 & 148 $\rightarrow$ 2.5 \\
Mumbai 2026-10-07             & 3 & 4.9  & 71.6 & 3.75 & 94.8 & 143 $\rightarrow$ 7.5 \\
Danube estuary 2025-08-17     & 3 & 3.9  & 78.4 & 3.22 & 95.9 & 157 $\rightarrow$ 6.4 \\
Danube estuary 2025-08-26     & 3 & 4.8  & 75.8 & 3.74 & 95.1 & 152 $\rightarrow$ 7.5 \\
Danube estuary 2025-10-31     & 3 & 8.3  & 72.5 & 6.33 & 91.3 & 145 $\rightarrow$ 12.7 \\
Danube estuary 2026-10-07     & 1 & 10.0 & 72.9 & 8.07 & 88.9 & 146 $\rightarrow$ 16.1 \\
Vancouver 2025-07-17          & 2 & 1.5  & 85.0 & 1.21 & 98.6 & 170 $\rightarrow$ 2.4 \\
Vancouver 2026-09-10          & 1 & 2.1  & 87.0 & 1.69 & 98.1 & 174 $\rightarrow$ 3.4 \\
Frying Pan Shoals 2026-11-03  & 1 & 1.2  & 79.3 & 0.91 & 98.9 & 159 $\rightarrow$ 1.8 \\
\hline
Total                         &   &      & 909.7 & 43.2 & 95.3 & 1819 $\rightarrow$ 86 \\
\hline
\end{tabular}
\end{table}

\begin{figure}[h]
    \centering
    \includegraphics[width=\columnwidth]{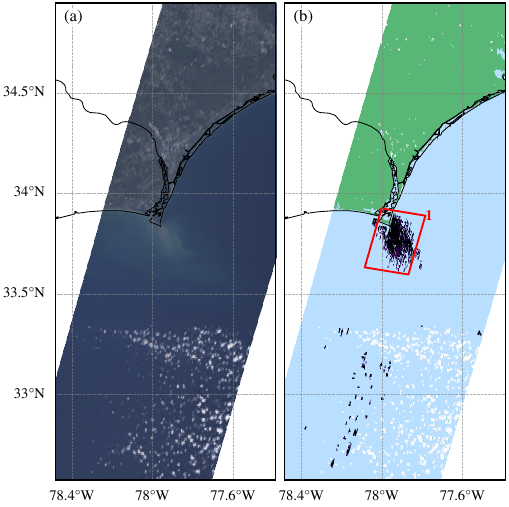}
    \caption{HYPSO-2 capture over Frying Pan Shoals, at the mouth of the Cape Fear River, on November 13$^{\mathrm{th}}$, 2026, at 16:15~UTC, processed onboard: (a) RGB image, (b) anomaly pixels and the downlink region selected onboard.}
    \label{fig:plume_fryingpan13}
\end{figure}

\begin{figure}[h]
    \centering
    \includegraphics[width=\columnwidth]{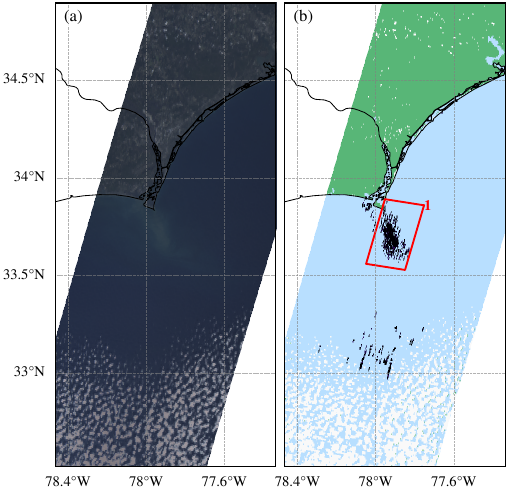}
    \caption{HYPSO-2 capture over Frying Pan Shoals, at the mouth of the Cape Fear River, on November 14$^{\mathrm{th}}$, 2026, at 16:17~UTC, processed onboard: (a) RGB image, (b) anomaly pixels and the downlink region selected onboard.}
    \label{fig:plume_fryingpan14}
\end{figure}

During the in-orbit campaign, two river plumes were captured at the mouth of the Cape Fear River. The captures, targeting Frying Pan Shoals, were acquired on 13 and 14 November 2026, and the river-plume detection was executed onboard HYPSO-2 after georeferencing. The resulting region mask was downlinked together with the full data cube to verify that the method ran successfully on the satellite and selected a correct region of interest (Figs.~\ref{fig:plume_fryingpan13} and~\ref{fig:plume_fryingpan14}).
In both captures, a single region covering the plume was selected, corresponding to 1.63\,\% and 1.61\,\% of the image area, as shown in Table~\ref{tab:plume_onboard}. Downlinking only these regions instead of the full \gls{hsing} cubes would reduce the downlink time from 162\,s and 134\,s, respectively, to 2.4\,s at 4\,Mbit/s.
The anomaly-detection step required 31.6\,s and 34.1\,s onboard, slightly more than the 28.40\,s average run-time of the segmentation and georeferencing pipeline, as reported in Table~\ref{tab:runtime}.

\begin{table}[!t]
\centering
\caption{Data reduction for the river-plume regions selected onboard HYPSO-2. Volumes are losslessly compressed with CCSDS-123; downlink time assumes 4\,Mbit/s.}
\label{tab:plume_onboard}
\footnotesize
\setlength{\tabcolsep}{2.5pt}
\begin{tabular}{lccccc}
\hline
Capture & Kept & Full & Crop & Red. & Downlink Time \\
 & [\%] & [MB] & [MB] & [\%] & [s] \\
\hline
Frying Pan Shoals 2026-11-13 & 1.63 & 81.1 & 1.21 & 98.5 & 162 $\rightarrow$ 2.4 \\
Frying Pan Shoals 2026-11-14 & 1.61 & 67.2 & 1.18 & 98.2 & 134 $\rightarrow$ 2.4 \\
\hline
\end{tabular}
\end{table}

\subsubsection{Case Study: Island Tracking}
\label{sec:case-island}

Island masks were generated for 10 captures onboard during the campaign, over Barbados, Bering Island, and eight over the Hawaiian Islands. For these, the island mask was produced onboard in $0.83 \pm 0.17$\,s, much faster than the georeferencing pipeline. The retained part of the image, keeping only island land and near-shore pixels, amounted to between 2.3\,\% and 6.1\,\% of the image.

\begin{figure}[!t]
    \centering
    \includegraphics[width=\columnwidth]{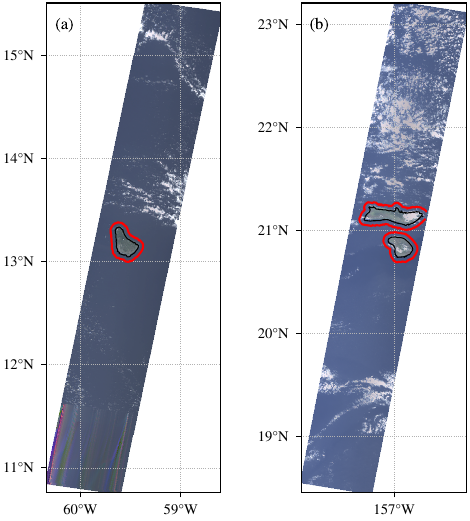}
    \caption{Island-tracking regions produced onboard HYPSO-2 during the in-orbit campaign: (a) Barbados, November 14$^{\mathrm{th}}$, 2026, 14:46~UTC; (b) Hawaiian Islands (Molokai and Lanai), November 15$^{\mathrm{th}}$, 2026, 21:10~UTC. The red line indicates the region selected onboard for downlink.}
    \label{fig:island_onboard}
\end{figure}

Fig.~\ref{fig:island_onboard} shows the selected regions, which are defined around the islands in open ocean with a margin of 5\,km.

The Barbados capture in Fig.~\ref{fig:island_onboard}(a) retains 2.3\,\% of the image, whereas the Hawaiian Islands capture in Fig.~\ref{fig:island_onboard}(b) retains 5.9\,\%, reflecting the larger combined area of Molokai and Lanai, as shown in Table~\ref{tab:island_onboard}.
The reduction in data volume was computed as for the river plumes using CCSDS-123 lossless compression of the full cube and the selected masked pixels.
Downlinking only these regions instead of the full \gls{hsing} cubes would reduce the downlink time from 122\,s to 3.6\,s and from 168\,s to 9.8\,s, respectively, at 4\,Mbit/s.
The striped pattern visible at the bottom of the Barbados capture in Fig.~\ref{fig:island_onboard}(a) indicates an incomplete downlink. The value of 61.1\,MB for the full compressed cube was therefore obtained from the capture metadata reported by the satellite. The comparison with the selected region still holds, since the island area is not affected by the data loss, which occurs outside the selected island region.

\begin{table}[!t]
\centering
\caption{Data reduction for the island regions selected onboard HYPSO-2. Volumes are losslessly compressed with CCSDS-123; downlink time assumes 4\,Mbit/s.}
\label{tab:island_onboard}
\footnotesize
\setlength{\tabcolsep}{2.5pt}
\begin{tabular}{lccccc}
\hline
Capture & Kept & Full & Crop & Red. & Downlink Time \\
 & [\%] & [MB] & [MB] & [\%] & [s] \\
\hline
Barbados 2026-11-14$^{*}$          & 2.3 & 61.1 & 1.79 & 97.1 & 122 $\rightarrow$ 3.6 \\
Hawaiian Islands 2026-11-15        & 5.9 & 84.0 & 4.90 & 94.2 & 168 $\rightarrow$ 9.8 \\
\hline
\multicolumn{6}{l}{\scriptsize $^{*}$Full cube volume size from capture metadata due to incomplete downlink.}
\end{tabular}
\end{table}

\section{Discussion}
Both geolocation refinement methods have proven capable of reducing the error to the sub-pixel level when evaluated on the set of manually selected \glspl{gcp}. In addition, no information was extracted from onboard \gls{adcs} or GNSS sensors, as only the predicted position and attitude quaternion were used. This demonstrates the robustness of the approach for small satellite missions where onboard GPS measurements may be unavailable, or the \gls{adcs} readout is not readily available due to the platform specifics.
\gls{megssi} outperforms contour matching in aggregate \gls{rmse} (0.59 vs.\ 0.94\,px), and reaches sub-pixel accuracy in more captures (19 vs.\ 13 out of 20). These results justify the selection of \gls{megssi} as the primary method for onboard georeferencing for HYPSO-2.
In orbit, \gls{megssi} produced a correction for 77\,\% of the captures within its nominal operating conditions, and for 88\,\% of those with less than 20\,\% cloud cover, demonstrating its wide applicability to global coastal targets.

The complete georeferencing pipeline measures an average run-time onboard the satellite of 28.40\,s, including direct georeferencing, semantic segmentation, and both indirect georeferencing refinement stages. Most processing was executed on the ARM Cortex-A9 PS, with only the segmentation stage accelerated on the FPGA. Despite the limited computational resources of the platform, the pipeline achieved sub-pixel georeferencing accuracy within operationally feasible run-times, demonstrating that indirect georeferencing can be performed onboard resource-constrained small satellites.

Expanding the method to more powerful hardware will be explored in future work, for satellites with better spatial resolution or more stringent run-times for the processing steps. In the current implementation, both refinement methods apply a single global correction per capture, expressed as a constant rotation of the camera frame for \gls{megssi}, which absorbs the \gls{adcs}, position, and timing errors, whereas contour matching estimates an affine transformation. Consequently, neither method accounts for time-varying errors during image acquisition, and modeling and correcting such effects represents a promising direction for further improving geolocation accuracy.

The two case studies demonstrate how accurate onboard geolocation can enable substantial reductions in downlinked data volume and transmission time. 
For river-plume anomaly detection, two captures processed onboard showed estimated reductions of 98.5\,\% and 98.2\,\% (Table~\ref{tab:plume_onboard}), which is consistent with the ground tests (Table~\ref{tab:plume_reduction}).
For the two island tracking examples, instead, the reduction ranged between 94.2 and 97.1\,\%. The savings, for both use cases, depend on the observed scene, and on the anomaly detection and region-selection settings.

In addition, the selected regions and the associated georeferencing data can be prioritized for downlink and analyzed on the ground without requiring a separate georeferencing step, enabling faster access to actionable information.
Island tracking particularly benefits from the achieved sub-pixel georeferencing accuracy. The 5\,km margin around the detected islands would be difficult to realize reliably with the initial direct-georeferencing error of 16.65 pixels. Moreover, the \gls{gshhs} reference database, already stored onboard for indirect georeferencing, is reused to define the extraction region, eliminating the need for additional onboard storage.

In the current implementation, anomaly detection is applied to every capture, without first identifying scenes likely to contain river plumes, and the relative threshold always selects the most anomalous water regions. These detections may therefore correspond to unrelated features, such as mislabeled clouds (Fig.~\ref{fig:plume_vancouver}) or shallow water regions in a predominantly open-ocean capture. 
Future work will therefore investigate target-driven scene selection, absolute anomaly criteria, and onboard anomaly characterization, similar to the approach demonstrated on $\Phi$sat-2~\cite{szywala2026onboard}.

\section{Conclusion}
In this paper, we presented an onboard georeferencing pipeline for the HYPSO-2 CubeSat. To the best of our knowledge, this is the first pipeline operating onboard a satellite that performs indirect absolute georeferencing of captures over coastal and lacustrine areas worldwide, using a coastline reference database (\gls{gshhs}) rather than target regions preloaded before launch. Two different georeferencing methods were implemented and tested, both achieving sub-pixel accuracy, with an \gls{rmse} of 0.59\,px for \gls{megssi} and 0.94\,px for contour matching, compared with 16.65\,px for direct georeferencing. Satellite autonomy is then explored by showing two use cases where the corrected geolocation onboard the satellite is used to select regions of interest, with an estimated reduction in data volume that would allow the relevant data to be downlinked from HYPSO-2 in a few seconds instead of several minutes.
The proposed pipeline extends accurate onboard georeferencing to small satellites with limited hardware, tackling a key problem for the future of autonomous satellite systems.

\section*{Conflict of Interest}
The authors declare no conflict of interest.

\section*{Acknowledgment}
During the preparation of this work, the authors used Claude (Anthropic) for language editing to improve the manuscript's clarity and to assist with parts of the onboard software and the data-analysis code. All AI-generated content, including code, was reviewed, edited, and verified by the authors, who take full responsibility for the content of this article.

\ifCLASSOPTIONcaptionsoff
  \newpage
\fi

\bibliographystyle{IEEEtran}
\bibliography{bibtex/bib/IEEEexample}

%

\begin{IEEEbiography}[{\includegraphics[width=1in,height=1.25in,clip,keepaspectratio]{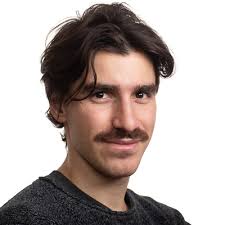}}]{Corrado Chiatante} (Member, IEEE) received the B.Sc. in Aerospace Engineering and the M. Sc. in Space Engineering from the Politecnico of Milano, Italy. He is currently pursuing a PhD with the Department of Electronic Systems at the Norwegian University of Science and Technology (NTNU). His main interests include the integration of small satellites with other data sources to enable cooperative Earth-observation in a system-of-system framework.
\end{IEEEbiography}

\begin{IEEEbiography}[{\includegraphics[width=1in,height=1.25in,clip,keepaspectratio]{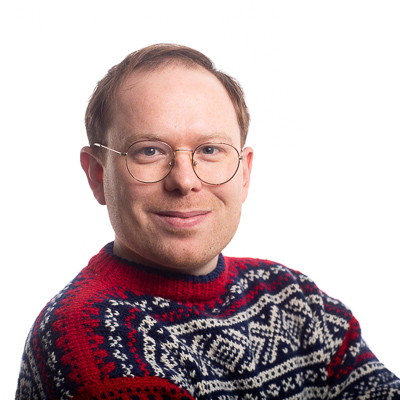}}]{Simen~L.~Eine}
received his B.Sc. and M.Sc. degrees in electrical engineering from \gls{ntnu} in 2022 and 2024, respectively. He is currently pursuing a PhD with the Department of Electronic Systems at \gls{ntnu}. His research focuses mainly on onboard processing that can enable autonomy in remote sensing satellites.
\end{IEEEbiography}

\begin{IEEEbiography}[{\includegraphics[width=1in,height=1.25in,clip,keepaspectratio]{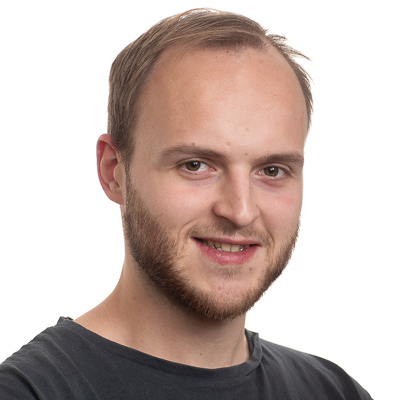}}]{Samuel~Boyle}
received his B.Eng. in Computer Science with Embedded Systems Engineering from the University of York in 2021 and joint M.Sc. in Embedded Computing Systems from Rheinland-Pfälzische Technische Universität Kaiserslautern-Landau and Norwegian University of Science and Technology (NTNU) in 2023. At this date, he is working towards a Ph.D. in Real-Time Onboard Data Processing for Satellite Missions at NTNU. His interests include embedded systems, algorithms, artificial intelligence and reconfigurable computing.
\end{IEEEbiography}

\begin{IEEEbiography}[{\includegraphics[width=1in,height=1.25in,clip,keepaspectratio]{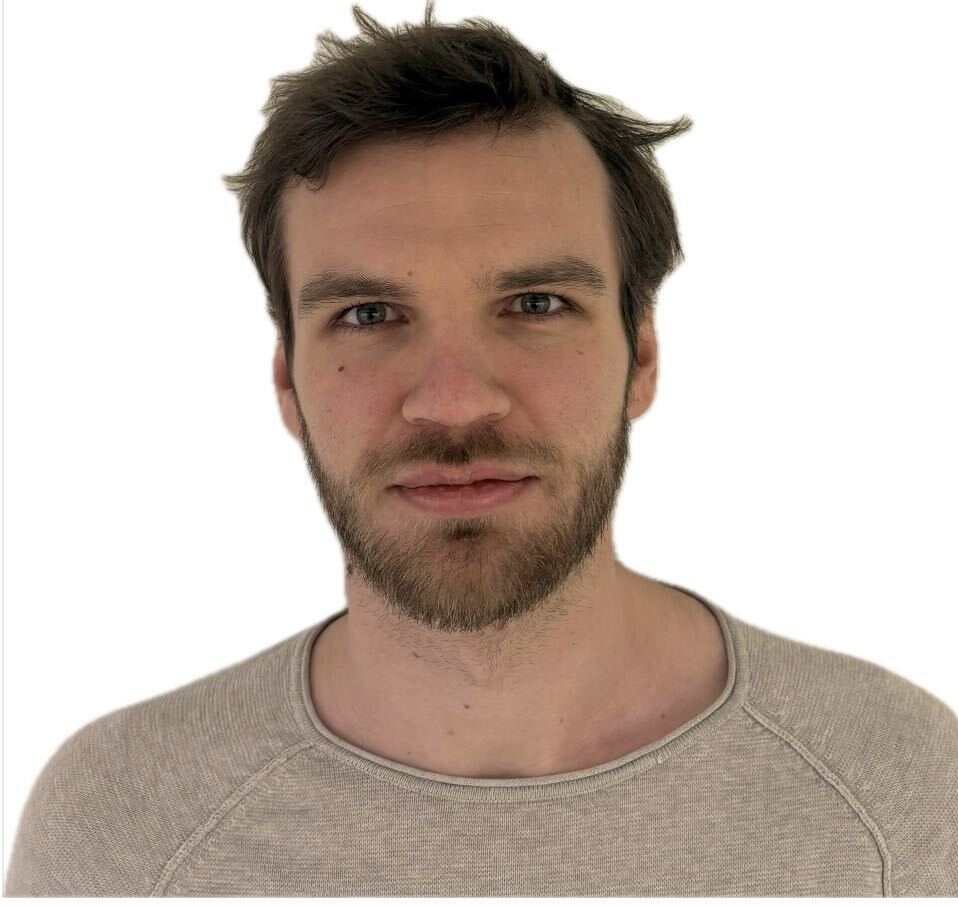}}]{Erik~Lewerenz} received his B.Sc. degree in Mathematics from the University of Heidelberg in 2022 and his M.Sc. degree in Computational Science from the Technical University of Braunschweig in 2025. He is currently pursuing a Ph.D. in Electronic Systems at NTNU as part of the SmallSatLab research group. His research is mainly focused on autonomous and automatic operations of the HYPSO satellites focusing on systems design and flight dynamics.
\end{IEEEbiography}

\begin{IEEEbiography}[{\includegraphics[width=1in,height=1.25in,clip,keepaspectratio]{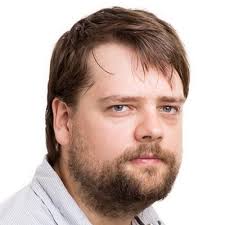}}]{Roger~Birkeland} (Member, IEEE) received the M.Sc. degree in electronic engineering and the Ph.D. degree in satellite communications from the Norwegian University of Science and Technology (NTNU), Trondheim, Norway, in 2007 and 2019, respectively.
He is currently an Associate Professor with the Department of Electronic Systems, NTNU, where he is managing satellite projects. His main interests include small satellite technologies and systems for optical and RF remote sensing as well as systems for heterogeneous communication for remote areas.
\end{IEEEbiography}

\begin{IEEEbiography}[{\includegraphics[width=1in,height=1.25in,clip,keepaspectratio]{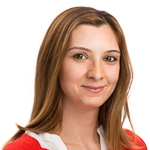}}]{Milica~Orlandić}
(Member, IEEE) received B.Sc. and M.Sc. degrees in electrical engineering from the University of Montenegro in 2007 and 2009, respectively, and the Ph.D. degree in electronics from the Norwegian University of Science and Technology (NTNU), Trondheim, Norway, in 2015. She has been holding the position of Associate Professor in Electronic Systems Engineering at NTNU since 2019. Her research interests include satellite system engineering, remote sensing imaging system design, and high-performance reconfigurable systems.
\end{IEEEbiography}




\end{document}

%% file: acronyms.tex
\newacronym{mbse}{MBSE}{Model-Based Systems Engineering}
\newacronym{eo}{EO}{Earth Observation}
\newacronym{usv}{USV}{Unmanned Surface Vehicle}
\newacronym{leo}{LEO}{Low Earth Orbit}
\newacronym{sso}{SSO}{Sun-Synchronous Orbit}
\newacronym{adcs}{ADCS}{Attitude Determination and Control System}

\newacronym{brcs}{BRCS}{Bistatic Radar Cross Section}
\newacronym{abi}{ABI}{Application Binary Interface}
\newacronym{prn}{PRN}{Pseudo Random Noise}
\newacronym{ai}{AI}{Artificial Intelligence}
\newacronym{api}{API}{Application Programming Interface}

\newacronym{bsp}{BSP}{Board Support Package}
\newacronym{bob}{BoB}{Break-out Board}
\newacronym{bip}{BIP}{Band Interleaved by Pixel}
\newacronym{bil}{BIL}{Band Interleaved by Line}
\newacronym{bsq}{BSQ}{Band Sequential}

\newacronym{can}{CAN}{Controller Area Network}
\newacronym{ccsds}{CCSDS}{Consultative Committee for Space Data Systems}
\newacronym{cli}{CLI}{Command Line Interface}
\newacronym{cots}{COTS}{Commercial Off-The-Shelf}
\newacronym{csp}{CSP}{Cubesat Space Protocol}

\newacronym{ddr}{DDR}{Double Data Rate}
\newacronym{dg}{DG}{Direct Georeferencing}
\newacronym{dma}{DMA}{Direct Memory Access}
\newacronym{dram}{DRAM}{Dynamic Random Access Memory}
\newacronym{dhcp}{DHCP}{Dynamic Host Configuration Protocol}

\newacronym{emio}{EMIO}{Extened Multiplexed Input/Output}
\newacronym{emmc}{eMMC}{embedded Multi Media Card}
\newacronym{eps}{EPS}{Electronic Power System}
\newacronym{esf}{ESF}{Edge Spread Function}

\newacronym{fit}{FIT}{Flattened Image Tree}
\newacronym{fsbl}{FSBL}{First Stage Bootloader}
\newacronym{fc}{FC}{Flight Computer}
\newacronym{fwhm}{FWHM}{Full Width Half Maximum}
\newacronym{gnss}{GNSS}{Global Navigational Satellite System}
\newacronym{gs}{GS}{Ground Station}
\newacronym{gsd}{GSD}{Ground Sample Distance}
\newacronym{grd}{GRD}{Ground Resolution Distance}
\newacronym{gui}{GUI}{Graphical User Inteface}

\newacronym{hab}{HAB}{Harmful Algal Bloom}
\newacronym{hdl}{HDL}{Hardware Description Language}
\newacronym{hls}{HLS}{High-Level Synthesis}
\newacronym{hsier}{HSI}{Hyperspectral Imager}
\newacronym{hsing}{HSI}{Hyperspectral Imaging}
\newacronym{hs}{HS}{Hyperspectral}
\newacronym{hw}{HW}{Hardware}

\newacronym{i2c}{I2C}{Inter Integrated Circuit}
\newacronym{io}{I/O}{Input / Output}
\newacronym{isro}{ISRO}{Indian Space Research Organization}
\newacronym{iss}{ISS}{International Space Station}

\newacronym{lsf}{LSF}{Line Spread Function}

\newacronym{mobip}{MOBIP}{Minimal On-Board Image Processing}

\newacronym{obip}{OBIP}{On-Board Image Processing}
\newacronym{os}{OS}{Operating System}
\newacronym{ocm}{OCM}{On Chip Memory}
\newacronym{opu}{OPU}{Onboard Processing Unit}

\newacronym{pcb}{PCB}{Printed Circuit Board}
\newacronym{pc}{PC}{Payload Controller}
\newacronym{pl}{PL}{Programmable Logic}
\newacronym{ps}{PS}{Processing System}

\newacronym{qspi}{QSPI}{Quad Serial Peripheral Interface}

\newacronym{rgb}{RGB}{Red Green Blue}
\newacronym{rtc}{RTC}{Real Time Clock}
\newacronym{rsa}{RSA}{Rivest–Shamir–Adleman}

\newacronym{sdk}{SDK}{Software Development Kit}
\newacronym{simd}{SIMD}{Single-Instruction-Multiple-Data}
\newacronym{snk}{SnK}{Smile and Keystone}
\newacronym{snr}{SNR}{Signal-to-Noise Ratio}
\newacronym{som}{SoM}{System-on-Module}
\newacronym{somap}{SOM}{Self-Organizing Map}
\newacronym{ssbl}{SSBL}{Second Stage Bootloader}
\newacronym{ssh}{SSH}{Secure Shell}
\newacronym{svm}{SVM}{Support Vector Machine}
\newacronym{subs}{Subs.}{Subsampling}

\newacronym{uart}{UART}{Universal Asynchronous Receiver-Transmitter}
\newacronym{usb}{USB}{Universan Serial Bus}

\newacronym{msi}{MSI}{Multi Spectral Instrument} 

\newacronym{eo1}{EO-1}{Earth Observing-1}
\newacronym{proba1}{PROBA-1}{Project for On-Board Autonomy 1}
\newacronym{chris}{CHRIS}{Compact High-Resolution Imaging Spectrometer}
\newacronym{hico}{HICO}{Hyperspectral Imager for the Coastal Ocean}
\newacronym{hisui}{HISUI}{Hyperspectral Imager Suite}
\newacronym{hysis}{HySIS}{HyperSpectral Imaging Satellite}
\newacronym{prisma}{PRISMA}{PRecursore IperSpettrale della Missione Applicativa}
\newacronym{enmap}{EnMAP}{Environmental Mapping and Analysis Program}
\newacronym{pace}{PACE}{Plankton, Aerosol, Cloud, Ocean Ecosystem}
\newacronym{chime}{CHIME}{Copernicus Hyperspectral Imaging Mission for the Environment}
\newacronym{hypsiri}{HyspIRI}{Hyperspectral Infrared Imager}
\newacronym{sbg}{SBG}{Surface Biology and Geology}
\newacronym{flex}{FLEX}{Fluorescence Explorer}
\newacronym{floris}{FLORIS}{FLuORescence Imaging Spectrometer}

\newacronym{ntnu}{NTNU}{Norwegian University of Science and Technology}
\newacronym{hypso}{HYPSO}{HYPerspectral Smallsat for Ocean observation}
\newacronym{hypso1}{HYPSO-1}{first HYPerspectral Smallsat for Ocean observation}
\newacronym{hypso2}{HYPSO-2}{first HYPerspectral Smallsat for Ocean observation}
\newacronym{maut}{MAUT}{Multi-attribute utility theory} 
\newacronym{cpu}{CPU}{Central Processing Unit} 
\newacronym{fpga}{FPGA}{Field Programmable Gate Array} 
\newacronym{tpu}{TPU}{Tensor Processing Unit}
\newacronym{gpu}{GPU}{Graphical Processing Unit} 
\newacronym{soc}{SoC}{System-on-a-Chip} 

\newacronym{dse}{DSE}{Design Space Exploration} 
\newacronym{svu}{SVU}{Single Value Utility function} 
\newacronym{mau}{MAU}{Multi-Attribute Utility function} 
\newacronym{flops}{FLOPS}{Floating point operations per second} 

\newacronym{enkf}{EnKF}{Ensemble Kalman Filter}

\newacronym{cmems}{CMEMS}{Copernicus Marine Environment Monitoring Service}

\newacronym{ddm}{DDM}{Delay-Doppler Map}
\newacronym{gnssr}{GNSS-R}{Global Navigation Satellite System Reflectometry}
\newacronym{esa}{ESA}{European Space Agency}
\newacronym{ransac}{RANSAC}{Random sample consensus}
\newacronym{dbscan}{DBSCAN}{Density-Based Spatial Clustering of Applications with Noise}

\newacronym{orb}{ORB}{Oriented FAST and Rotated BRIEF}
\newacronym{sift}{SIFT}{Scale-Invariant Feature Transform}
\newacronym{brisk}{BRISK}{Binary Robust Invariant Scalable Keypoints}
\newacronym{tle}{TLE}{Two-Line-Element}
\newacronym{gcp}{GCP}{Ground Control Point}
\newacronym{top}{ToP}{Time-of-Passing}
\newacronym{icp}{ICP}{Iterative Closest Point}

\newacronym{itrf}{ITRF}{International Terrestrial Reference Frame}
\newacronym{teme}{TEME}{True Equator, Mean Equinox}
\newacronym{gshhs}{GSHHS}{Global Self-consistent, Hierarchical, High-resolution Shorelines}

\newacronym{wgs}{WGS84}{World Geodetic System 1984}
\newacronym{ecef}{ECEF}{Earth-centered, Earth-fixed}
\newacronym{eci}{ECI}{Earth-centered Inertial}

\newacronym{rmse}{RMSE}{Root Mean Square Error}
\newacronym{mser}{MSER}{Maximally Stable Extremal Region}

\newacronym{dem}{DEM}{Digital Elevation Model}

\newacronym{bfmatcher}{BFMatcher}{Brute-Force Matcher}
\newacronym{flann}{FLANN}{Fast Library for Approximate Nearest Neighbors}

\newacronym{nrcim}{NR-CIM}{Non Rigid-Coastline Inflection Point method}

\newacronym{megssi}{MEGSSI}{Memory-Efficient Georeferencing of Segmented Satellite Imagery}
\newacronym{slerp}{SLERP}{spherical linear interpolation}
\newacronym{lvlh}{LVLH}{Local Vertical, Local Horizontal}

\newacronym{vpu}{VPU}{Vision Processing Unit}
\newacronym{rx}{RX}{Reed--Xiaoli}
\newacronym{cnn}{CNN}{Convolutional Neural Network}

%% file: Figures/flowchart-overview-tikz.tex
\definecolor{opuF}{HTML}{F5F5F5}\definecolor{opuD}{HTML}{666666}%
\definecolor{datF}{HTML}{DAE8FC}\definecolor{datD}{HTML}{6C8EBF}%
\definecolor{prcF}{HTML}{F8CECC}\definecolor{prcD}{HTML}{B85450}%
\definecolor{cpuF}{HTML}{FFF2CC}\definecolor{cpuD}{HTML}{D6B656}%
\definecolor{ucF}{HTML}{FFE6CC}\definecolor{ucD}{HTML}{D79B00}%
\begin{tikzpicture}[x=0.0198cm, y=-0.021cm, font=\footnotesize,
    >={Stealth[length=1.8mm, width=1.4mm]},
    arr/.style={->, thick},
    prc/.style={semithick, fill=prcF, draw=prcD},
    dat/.style={semithick, fill=datF, draw=datD, rounded corners=3pt},
    txt/.style={align=center, inner sep=0pt},
]
\newcommand{\bx}[6]{
  \draw[#1] (#2,#3) rectangle ++(#4,#5);
  \node[txt, text width=#4*0.0198cm-0.08cm] at ($(#2,#3)+(#4/2,#5/2)$) {#6};}

\draw[thick, draw=opuD, fill=opuF] (8,62) rectangle (450,690);
\draw[thick, draw=opuD, fill=opuD!25] (8,62) rectangle (450,84);
\node[font=\footnotesize\bfseries] at (229,73) {Onboard HYPSO-2};
\draw[semithick, fill=cpuF, draw=cpuD] (36,206) rectangle (356,520);
\node[anchor=north west, inner sep=3pt] at (36,206) {Georeferencing pipeline};
\draw[thick, dashed, fill=ucF, draw=ucD] (40,552) rectangle (360,664);
\node[anchor=north west, inner sep=3pt, font=\footnotesize\bfseries] at (40,552) {Onboard use cases};

\bx{dat}{61}{0}{336}{38}{\textbf{Uplink} (ground)\\TLE, commanded quaternions, timestamps}
\bx{dat}{76}{97}{264}{38}{\textbf{Acquisition}: hyperspectral cube}
\bx{dat}{362}{151}{84}{38}{Labels}
\bx{dat}{132.5}{440}{135}{38}{Corrected\\geolocation maps}
\bx{dat}{42}{720}{336}{38}{\textbf{Downlink} (ground): compressed cube, labels,\\corrected geolocation maps, region masks, logs}

\bx{prc}{76}{151}{264}{38}{\textbf{FPGA}: 1D-CNN\\sea--land--cloud segmentation}
\bx{prc}{76}{229}{264}{38}{\textbf{Direct georeferencing}\\(SGP4 + commanded attitude)}
\bx{prc}{76}{283}{264}{38}{\textbf{Grid generation \& resampling}\\(Forward fill + GSHHS raster)}
\bx{prc}{76}{337}{126}{50}{\textbf{MEGSSI}\\FAST+BRIEF,\\boresight calib.}
\bx{prc}{216}{337}{126}{50}{\textbf{Contour matching}\\Region pairing,\\energy-map search}
\bx{prc}{50}{599}{150}{50}{\textbf{Island tracking}\\(GSHHS +\\MEGSSI grid)}
\bx{prc}{212}{599}{140}{50}{\textbf{River-plume}\\\textbf{anomaly detection}\\(Cube + Labels)}

\draw[arr] (229,38) -- (229,50) -- (20,50) -- (20,248) -- (76,248);   
\draw[arr] (208,135) -- (208,151);                                     
\draw[arr] (340,170) -- (362,170);                                     
\draw[arr] (401,189) -- (401,302) -- (340,302);                        
\draw[arr] (401,189) -- (401,624) -- (352,624);                        
\draw[arr] (208,267) -- (208,283);                                     
\draw[arr] (139,321) -- (139,337);                                     
\draw[arr] (279,321) -- (279,337);                                     
\draw[arr] (139,387) -- (139,413.5) -- (175.7,413.5) -- (175.7,440);   
\draw[arr] (279,387) -- (279,413.5) -- (233.75,413.5) -- (233.75,440); 
\draw[arr] (200,478) -- (200,538.5) -- (182,538.5) -- (182,599);       
\draw[arr, dashed] (220,478) -- (220,538.5) -- (281,538.5) -- (281,599); 
\draw[arr] (229,690) -- (229,720);                                     
\end{tikzpicture}%

%% file: Figures/processing-overview-tikz.tex
\definecolor{opuF}{HTML}{F5F5F5}\definecolor{opuD}{HTML}{666666}%
\definecolor{cpuF}{HTML}{FFF2CC}\definecolor{cpuD}{HTML}{D6B656}%
\definecolor{fpgF}{HTML}{E1D5E7}\definecolor{fpgD}{HTML}{9673A6}%
\definecolor{hwF}{HTML}{FFE6CC}\definecolor{hwD}{HTML}{D79B00}%
\definecolor{datF}{HTML}{DAE8FC}\definecolor{datD}{HTML}{6C8EBF}%
\definecolor{prcF}{HTML}{F8CECC}\definecolor{prcD}{HTML}{B85450}%
\definecolor{gsF}{HTML}{B1DDF0}\definecolor{gsD}{HTML}{10739E}%
\definecolor{busF}{HTML}{D5E8D4}\definecolor{busD}{HTML}{82B366}%
\begin{tikzpicture}[x=1.22cm, font=\footnotesize,
    >={Stealth[length=1.5mm, width=1.2mm]},
    arr/.style={->, semithick},
    ln/.style={semithick},
    bx/.style={draw, semithick, align=center, inner sep=1pt},
    dat/.style={bx, rounded corners=3pt, fill=datF, draw=datD},
    prc/.style={bx, fill=prcF, draw=prcD},
    hw/.style={bx, fill=hwF, draw=hwD},
    bus/.style={bx, fill=busF, draw=busD},
    grp/.style={font=\scriptsize, inner sep=2pt},
]
\newcommand{\hopv}[2]{-- (#1,#2+0.09) arc[start angle=90, end angle=-90, radius=0.09cm]}

\useasboundingbox (-0.45,-0.05) rectangle (8.65,11.25);
\draw[semithick, fill=opuF, draw=opuD] (0.2,0.0) rectangle (8.6,9.4);
\node[grp, anchor=north west, text=opuD] at (0.2,9.4) {OPU};
\draw[semithick, fill=cpuF, draw=cpuD] (1.8,1.3) rectangle (8.45,7.7);
\node[grp, anchor=north west] at (1.8,7.7) {CPU};
\draw[semithick, fill=fpgF, draw=fpgD] (4.5,7.97) rectangle (6.35,9.27);
\node[grp, anchor=north west] at (4.5,9.27) {FPGA};
\draw[ln, dashed] (1.9,3.85) rectangle (6.05,6.6);
\node[font=\scriptsize, rotate=90, inner sep=0pt] at (2.1,5.225) {Indirect georeferencing};

\node[bx, fill=orange!15, draw=orange!70, minimum width=2.352cm, minimum height=0.55cm] (gs) at (1.6,10.95) {Ground station};
\node[bus, minimum width=2.352cm, minimum height=0.75cm] (pc)  at (1.6,9.9)  {Payload\\controller (PC)};
\node[bus, minimum width=2.128cm, minimum height=0.75cm] (cam) at (7.45,9.9) {Hyperspectral\\camera};
\draw[arr] ($(pc.north)+(-0.45,0)$) -- node[left, font=\scriptsize]{X-band} ($(gs.south)+(-0.45,0)$);
\draw[semithick, <->] ($(gs.south)+(0.45,0)$) -- node[right, font=\scriptsize]{S-band} ($(pc.north)+(0.45,0)$);
\node[dat, minimum width=2.576cm, minimum height=1.0cm] (cmd)   at (1.6,8.5)  {Uplinked TLE,\\quaternions,\\timestamps};
\node[dat, minimum width=1.680cm, minimum height=1.0cm] (lbl)   at (3.6,8.5)  {Sea--land--\\cloud\\labels};
\node[dat, minimum width=1.792cm, minimum height=1.1cm] (cube)  at (7.45,8.5) {Hyperspectral\\cube};
\node[dat, minimum width=1.400cm, minimum height=0.75cm] (gshhs) at (1.0,4.9) {GSHHS\\database};
\node[prc, minimum width=1.65cm, minimum height=0.34cm] (cnn)  at (5.42,8.68)  {1D-CNN};
\node[prc, minimum width=1.65cm, minimum height=0.34cm] (comp) at (5.42,8.24) {CCSDS-123};

\node[prc, minimum width=2.016cm, minimum height=0.5cm]  (dg)  at (3.85,7.15)  {Direct georef.};
\node[prc, minimum width=1.456cm, minimum height=0.75cm] (cm)  at (3.0,5.05) {Contour\\matching};
\node[prc, minimum width=1.904cm, minimum height=0.75cm] (meg) at (4.85,5.05) {MEGSSI};
\node[prc, minimum width=2.352cm, minimum height=0.55cm] (isl) at (4.0,2.25) {Island tracking};
\node[prc, minimum width=1.792cm, minimum height=0.75cm] (ad)  at (7.35,2.25) {Anomaly\\detection};

\node[dat, rounded corners=0pt, minimum width=8.736cm, minimum height=0.75cm] (st) at (4.4,0.575)
  {Stored on OPU SD card: compressed cube, labels, corrected grids,\\island mask, anomaly mask, logs};

\draw[arr] (pc.south) -- (cmd.north);
\draw[arr] (cam.south) -- (cube.north);
\draw[arr] (cube.west |- cnn) -- (cnn.east);
\draw[arr] (cube.west |- comp) -- (comp.east);
\draw[arr] (cnn.west) -- (lbl.east |- cnn);

\draw[arr] (cmd.south) |- (dg.west);
\draw[ln]  (lbl.south) -- (3.6,7.82);
\draw[ln]  (2.5,7.82) -- (6.95,7.82);
\draw[arr] (2.5,7.82) \hopv{2.5}{7.15} -- (2.5,5.425);              
\draw[arr] (5.15,7.82) -- (5.15,5.425);                               
\draw[arr] (6.95,7.82) -- (6.95,2.625);                             
\draw[arr] (7.6,7.95) -- (7.6,2.625);                               
\draw[ln]  (dg.south) -- (3.85,6.3);
\draw[arr] (3.85,6.3) -| (3.3,5.425);                                
\draw[arr] (3.85,6.3) -| (4.4,5.425);                                
\draw[arr] (gshhs.north) |- (1.9,6.0);                             

\draw[arr] (gshhs.south) -- (1.0,2.25) -- (isl.west);               
\draw[arr] (4.6,4.675) -- (4.6,2.525);                              

\draw[arr] (2.5,4.675) \hopv{2.5}{3.3} \hopv{2.5}{2.25} -- (2.5,0.95);  
\draw[arr] (4.6,3.3) -- (2.05,3.3) \hopv{2.05}{2.25} -- (2.05,0.95);   
\draw[arr] (isl.south) -- (4.0,0.95);                                  
\draw[arr] (ad.south) -- (7.35,0.95);                                   
\draw[arr] (comp.south) \hopv{5.42}{7.82} -- (5.42,7.4) -- (6.3,7.4) -- (6.3,0.95); 

\draw[arr] (st.west) -- (-0.25,0.575) -- node[pos=0.45, rotate=90, fill=white, font=\scriptsize, inner sep=1pt]{Buffering to PC} (-0.25,9.9) -- (pc.west);
\end{tikzpicture}%